%% file: main.tex
\documentclass[sigconf,nonacm,acmthm=false]{acmart}
\pdfinfoomitdate=1\pdftrailerid{}

\setcopyright{none}
\usepackage{mathtools}
\usepackage{xurl}   %
\usepackage{xcolor}
\usepackage{tikz}
\usepackage{algorithm}
\usepackage{algpseudocode}
\usetikzlibrary{arrows.meta}
\usepackage[framemethod=TikZ]{mdframed}
\usepackage{placeins}
\usepackage{array}
\usepackage{capt-of}

\newtheoremstyle{pinkdefinition}
  {3pt}
  {3pt}
  {\normalfont}
  {}
  {\bfseries}
  {.}
  {0.5em}
  {\textbf{#1 #2}\thmnote{\textbf{ (#3)}}}

\theoremstyle{pinkdefinition}
\newtheorem{definition}{Definition}
\theoremstyle{plain}
\newtheorem{lemma}{Lemma}
\newtheorem{theorem}{Theorem}
\newtheorem{proposition}{Proposition}
\newtheorem{corollary}{Corollary}

\mdfdefinestyle{resultbox}{%
  linecolor=gray!60,
  linewidth=0.5pt,
  backgroundcolor=gray!8,
  roundcorner=2pt,
  innertopmargin=2pt,
  innerbottommargin=2pt,
  innerleftmargin=4pt,
  innerrightmargin=4pt,
  skipabove=3pt,
  skipbelow=3pt,
}
\surroundwithmdframed[style=resultbox]{lemma}
\surroundwithmdframed[style=resultbox]{theorem}
\surroundwithmdframed[style=resultbox]{proposition}
\surroundwithmdframed[style=resultbox]{corollary}

\newcommand{\R}{\mathbb{R}}

\newcommand{\cB}{\mathcal{B}}
\newcommand{\norm}[1]{\left\lVert #1 \right\rVert}

\newcommand{\Prb}{\mathbb{P}}

\newcommand{\rmk}[1]{#1}
\newenvironment{linimpact}{\par\begingroup}{\par\endgroup}
\newenvironment{linadd}{\par\begingroup}{\par\endgroup}
\newenvironment{linproofadd}{\par\begingroup}{\par\endgroup}
\newcommand{\add}[1]{#1}
\newcommand{\pOneAdd}[1]{#1}
\newcounter{appx}
\renewcommand{\theappx}{\Alph{appx}}
\newcommand{\app}[2]{\refstepcounter{appx}\setcounter{subsection}{0}\setcounter{subsubsection}{0}\renewcommand{\thesubsection}{\theappx.\arabic{subsection}}\renewcommand{\thesubsubsection}{\thesubsection.\arabic{subsubsection}}\renewcommand{\theHsubsection}{app.\theappx.\arabic{subsection}}\renewcommand{\theHsubsubsection}{app.\theappx.\arabic{subsection}.\arabic{subsubsection}}\section*{Appendix \theappx. #1}\addcontentsline{toc}{section}{\protect\numberline{\theappx}#1}\label{#2}}
\newcommand{\usedin}[2]{%
  \par\nobreak\noindent{\small\itshape Used in \hyperlink{#1}{#2}.}\par\smallskip}

\newcommand{\argumentroadmap}{%
\begin{center}
\small\textbf{Overview of the paper's argument}\par\smallskip
\resizebox{\linewidth}{!}{%
\begin{tikzpicture}[>=Latex]
\tikzset{
  roadbox/.style={
    draw=black!55,
    fill=black!3,
    rounded corners=1.5pt,
    minimum width=3.2cm,
    minimum height=1.35cm,
    text width=2.95cm,
    align=center,
    font=\footnotesize,
    inner sep=2pt
  }
}

\node[roadbox] (risk) at (0,0) {
  \textbf{Inference risk (\S4)}\\
  Cross-fragment correlations\\
  enable inference
};

\node[roadbox] (scope) at (3.85,0) {
  \textbf{Privacy scope (\S5)}\\
  What must a DP\\
  guarantee protect?
};

\node[roadbox] (cost) at (3.85,-1.85) {
  \textbf{Calibration cost (\S6)}\\
  What noise does this\\
  protection require?
};

\node[roadbox] (validation) at (0,-1.85) {
  \textbf{Validation (\S7)}\\
  Do experiments confirm\\
  the predictions?
};

\draw[-{Latex},semithick]
  (risk.east) -- (scope.west);
\draw[-{Latex},semithick]
  (scope.south) -- (cost.north);
\draw[-{Latex},semithick]
  (cost.west) -- (validation.east);

\end{tikzpicture}}
\end{center}}

\definecolor{adjcellfill}{RGB}{243,243,243}
\definecolor{adjrowfill}{RGB}{255,242,205}
\definecolor{adjchangefill}{RGB}{160,203,232}
\colorlet{adjgridline}{black!55}
\colorlet{todocol}{black}
\DeclareRobustCommand{\swatch}[1]{%
  \raisebox{-0.2ex}{\setlength{\fboxsep}{0pt}\setlength{\fboxrule}{0.3pt}%
  \fcolorbox{adjgridline}{#1}{\rule{0pt}{0.75ex}\rule{0.75ex}{0pt}}}}
\colorlet{adjvoid}{red!70!black}

\newcommand{\adjgrid}{%
  \draw[adjgridline] (0,0) rectangle (4,3);
  \foreach \x in {1,2,3}{\draw[adjgridline] (\x,0) -- (\x,3);}%
  \foreach \y in {1,2}{\draw[adjgridline] (0,\y) -- (4,\y);}%
}

\newcommand{\adjlabels}[1]{%
  \node[font=\normalsize] at (2,3.95) {$#1$};
  \foreach \mm in {1,2,3,4}{\node[font=\scriptsize] at (\mm-0.5,3.35) {$P_\mm$};}%
  \foreach \y/\lbl in {2.5/1,1.5/{i^\star},0.5/N}{%
    \node[left,font=\scriptsize] at (-0.12,\y) {$\lbl$};}%
}

\newcommand{\adjentries}{%
  \fill[adjcellfill] (0,0) rectangle (4,3);
  \fill[adjrowfill] (0,1) rectangle (4,2);
  \foreach \y/\uu in {2.5/1,1.5/{i^\star},0.5/N}{%
    \foreach \mm in {1,2,3,4}{%
      \node[font=\scriptsize] at (\mm-0.5,\y) {$h_{\uu,\mm}$};}}%
}

\newcommand{\adjpanel}[3]{%
  \adjentries
  \foreach \mm in {#2}{%
    \fill[adjchangefill] (\mm-1,1) rectangle (\mm,2);
    \node[font=\scriptsize] at (\mm-0.5,1.5) {$#3_{i^\star,\mm}$};}%
  \adjgrid
  \adjlabels{#1}%
}

\newcommand{\adjpanelvoid}[2]{%
  \adjentries
  \foreach \mm in {#2}{%
    \fill[white] (\mm-1,1) rectangle (\mm,2);
    \node[font=\scriptsize,text=adjvoid] at (\mm-0.5,1.5) {absent};}%
  \adjgrid
  \foreach \mm in {#2}{%
    \draw[adjvoid,densely dashed,semithick] (\mm-1,1) rectangle (\mm,2);}%
  \adjlabels{#1}%
}

\definecolor{vflrawfill}{RGB}{206,219,233}
\colorlet{vflaccent}{adjchangefill!60!black}

\newcommand{\vflnet}[2]{%
  \begin{scope}[shift={({#1},{#2})},line width=0.2pt]
    \foreach \ya in {0.2,0,-0.2}{\foreach \yb in {0.28,-0.28}{
      \draw[black!45] (-0.3,\ya) -- (0,\yb);}}
    \foreach \ya in {0.28,-0.28}{\foreach \yb in {0.16,-0.16}{
      \draw[black!45] (0,\ya) -- (0.3,\yb);}}
    \foreach \ya in {0.2,0,-0.2}{\filldraw[fill=black!18,draw=black!55] (-0.3,\ya) circle (0.062);}
    \foreach \ya in {0.28,-0.28}{\filldraw[fill=black!18,draw=black!55] (0,\ya) circle (0.062);}
    \foreach \ya in {0.16,-0.16}{\filldraw[fill=black!18,draw=black!55] (0.3,\ya) circle (0.062);}
  \end{scope}}

\newcommand{\vfldb}[2]{%
  \begin{scope}[shift={({#1},{#2})},line width=0.3pt,draw=black!70]
    \filldraw[fill=white] (-0.2,0.13) -- (-0.2,-0.13) arc (180:360:0.2 and 0.075)
      -- (0.2,0.13) arc (0:180:0.2 and 0.075) -- cycle;
    \filldraw[fill=white] (0,0.13) ellipse (0.2 and 0.075);
    \draw (-0.2,0.0) arc (180:360:0.2 and 0.075);
  \end{scope}}

\newcommand{\vfluser}[2]{%
  \begin{scope}[shift={({#1},{#2})},scale=0.82]
    \fill[black!80] (0,0.075) circle (0.05);
    \fill[black!80] (-0.085,-0.13) -- (-0.085,-0.055)
      arc (180:0:0.085 and 0.075) -- (0.085,-0.13) -- cycle;
  \end{scope}}

\newcommand{\vflserver}[2]{%
  \begin{scope}[shift={({#1},{#2})},line width=0.4pt,draw=black!70]
    \filldraw[fill=white,rounded corners=1.5pt] (-0.23,-0.44) rectangle (0.23,0.44);
    \foreach \y in {0.27,0.15,0.03}{\draw (-0.14,\y) -- (0.14,\y);}
    \draw (0,-0.24) circle (0.045);
  \end{scope}}

\title{Understanding Differential Privacy Guarantees in Split Vertical Federated Learning}
\author{Maxime Cacace-Soret}
\affiliation{
  \institution{The Graduate University for Advanced Studies, SOKENDAI}
  \city{Hayama}
  \country{Japan}
}
\affiliation{
  \institution{National Institute of Informatics}
  \city{Tokyo}
  \country{Japan}
}
\email{mcacacesoret@nii.ac.jp}

\author{Takao Murakami}
\affiliation{
  \institution{The Institute of Statistical Mathematics}
  \city{Tokyo}
  \country{Japan}
}
\affiliation{
  \institution{National Institute of Advanced Industrial Science and Technology}
  \city{Tokyo}
  \country{Japan}
}
\affiliation{
  \institution{RIKEN AIP}
  \city{Tokyo}
  \country{Japan}
}

\author{Isao Echizen}
\affiliation{
  \institution{National Institute of Informatics}
  \city{Tokyo}
  \country{Japan}
}
\affiliation{
  \institution{The Graduate University for Advanced Studies, SOKENDAI}
  \city{Hayama}
  \country{Japan}
}
\affiliation{
  \institution{The University of Tokyo}
  \city{Tokyo}
  \country{Japan}
}

\renewcommand{\shortauthors}{Cacace-Soret et al.}

\begin{document}
\begin{abstract}
Vertical federated learning (VFL) enables parties holding different features about the same users to train a joint model by exchanging intermediate results rather than their raw data. In this setting, differential privacy (DP) can limit the information disclosed through these exchanges. However, in VFL, data held by different parties may be statistically dependent. These dependencies can persist after encoding, allowing an attacker to infer private data from representations released by other parties, particularly when protection levels are heterogeneous. We demonstrate this risk through a reconstruction attack, which motivates a closer examination of privacy guarantees in VFL. To clarify their scope, we develop a framework for formalizing privacy guarantees across common VFL settings. We introduce a unified framework of adjacency relations in VFL, covering different protection granularities and types of changes, including settings with partially observed users. Building on this framework, we study noise calibration for VFL protocols that release intermediate embeddings. Our analysis of linear releases then reveals that the cost of differential privacy strongly depends on how representations are combined: at a fixed privacy budget, the required noise can exhibit sublinear to linear growth with the number of protected fragments. Experiments on tabular and image datasets confirm these predicted calibration gaps, providing a common basis for analyzing the scope and cost of DP guarantees across embedding-based VFL protocols. We also examine existing split-VFL mechanisms and compare their utility under matched user-level embedding privacy budgets.
\end{abstract}


\maketitle

\section{Introduction}

Among decentralized machine learning protocols, federated learning has emerged as a standard paradigm for training models without centralizing raw data \citep{mcmahan2017communication}, and is typically categorized into horizontal, vertical, and transfer settings depending on how data are partitioned across parties \citep{yang2019federated}. Vertical federated learning (VFL) specifically addresses scenarios where several parties hold different attributes of overlapping users, meaning that a user is not a single record at one party, but rather information split across multiple entities. To coordinate training or inference, many VFL protocols rely on an active party holding the labels to process intermediate quantities computed by the other parties.

Although raw data remain local, VFL protocols still exchange quantities derived from them, leading privacy-preserving approaches to rely either on cryptographic primitives to hide intermediate computations or on differential privacy (DP) to limit what can be inferred from the exchanged representations \citep{yang2023surveyverticalfederatedlearning}. However, prior work has shown that VFL protocols remain vulnerable to attacks \citep{mao2024secure,yang2024uifv}, notably those exploiting correlations across parties' data \citep{liu2025pasta}. We first investigate whether these correlations persist in released embeddings and can be exploited to infer information about a target fragment, even when it receives stronger DP protection than the rest.

This raises a broader question of what a DP guarantee actually protects in VFL, as any such guarantee depends on the chosen adjacency relation, which specifies what constitutes a change between neighboring datasets and determines both the unit of protection and the noise calibration. In VFL, each party holds a subset of a user's attributes, which we refer to as a \emph{fragment}, meaning a complete user consists of $M$ potentially correlated fragments across the $M$ parties. Defining adjacency is therefore subtle, since a neighboring change may concern a single fragment, all $M$ fragments, or an intermediate subset depending on the target guarantee, a choice we term the \emph{protected granularity}.

While this distinction assumes a complete user representation with one fragment per party, realistic VFL deployments rarely satisfy this condition, as parties may only partially overlap and a user can be observed by fewer than $M$ parties. Because such settings involve both missing values and changing presence patterns, we incorporate multi-fragment and add/remove adjacencies into our privacy model.

We address these questions in the context of split VFL protocols, where each party sends an intermediate representation, or embedding, to the active party to be combined for prediction \citep{romanini2021pyverticalverticalfederatedlearning}. Specifically, we distinguish DP with respect to the underlying raw training data from DP with respect to the embeddings themselves, focusing on the latter as it directly constrains the distinguishability of released representations and is particularly relevant to embedding inversion attacks.

DP mechanisms for split VFL are typically designed under convenient assumptions, such as fully aligned users and individually visible releases, and their guarantee is stated for that setting only. Constraints of deployed split-VFL systems, such as missing features or secure aggregation, are rarely supported by design. Beyond the choice of protected granularity, a second fundamental question arises: \emph{How does the design of VFL protocols affect the cost of differential privacy?} In particular, we analyze how the release structure and differences in sensitivity across parties jointly determine the noise cost of protecting multiple fragments.

Our contributions are as follows:
\begin{itemize}
    \item \textbf{Cross-party inference risk.} We introduce a reconstruction attack that exploits statistical dependencies between embeddings of the same user released by different parties, enabling the reconstruction of private fragments despite fragment-level DP guarantees, particularly when protection levels differ across parties.

    \item \textbf{Privacy granularity and its calibration cost.} We characterize how protected granularity affects noise calibration in split VFL. We define a family of replacement and add/remove adjacency relations covering arbitrary subsets of a user's fragments, including partially observed users. Under these relations, we derive exact sensitivities for general linear releases of intermediate representations. We establish tight bounds on the calibration gap, showing that extending fragment-level guarantees to protect $k$ fragments can require nearly $k$ times as much noise as direct calibration.

    \item \textbf{Empirical assessment of DP in split VFL.}
    \begin{itemize}
        \item \textbf{Existing mechanisms.} We reassess the scope and budgets of published DP guarantees and compare nine split-VFL mechanisms under matched user-level embedding privacy budgets, revealing substantial differences in privacy coverage and utility.
        \item \textbf{Practical implications of privacy calibration.} We quantify the utility cost of different privacy calibration strategies and show how protocol design can amplify or mitigate this cost. We further assess the impact of protection granularity on cross-party inference.
    \end{itemize}
\end{itemize}

\argumentroadmap

\hypertarget{sec:audit}{}
\section{Related Work: An Analysis of Differential Privacy Guarantees in VFL}

Privacy in federated learning has been studied extensively
\citep{mcmahan2017communication,yang2019federated}, with differential privacy
among the standard defenses against inference on users' data
\citep{dwork2014algorithmic}. In VFL, DP is used alongside or as an alternative
to cryptographic and secure-computation techniques
\citep{yang2023surveyverticalfederatedlearning,liu2024vertical,khan2025structuredvfl}.
Because users' attributes are distributed across parties, VFL privacy analysis
differs from the horizontal setting
\citep{yang2019federated,liu2024vertical,yang2023surveyverticalfederatedlearning}.

DP-VFL mechanisms protect different quantities depending on the learning
primitive. Appendix~\ref{app:audit} classifies these objects and audits the
papers individually. We next distinguish the protected object from the privacy
unit and adjacency relation that define each guarantee.

\paragraph{Privacy units and adjacency relations in DP-VFL}
Two mechanisms applied to the same object can be calibrated on different
neighborhoods. The protected unit is determined by the adjacency relation,
not by the protected object alone \citep{dwork2014algorithmic}.
This relation is first described by its granularity.  Below fragment level,
the change applies only to a portion of what a party holds on an individual
\citep{li2022opboost,tian2024federboost,zhang2025dptbvfl}. At the fragment
level, everything held by a party about an individual
\citep{cohenaddad2023primitives,tang2025data,wang2020hybrid,zhu2023pivodl}.  At
the user level everything held by all the parties about one individual
\citep{wang2023unified,wu2024practical,zhang2025dpzv}.  Finally at the party
level, everything held by an organization across all individuals
\citep{xie2024improving}.

Independently of granularity, adjacency may involve the replacement of an
elementary unit by another admissible one
\citep{chen2022vertically,cohenaddad2023primitives,takahashi2023eliminating,tang2025data,tian2024federboost,wang2020hybrid,wang2023unified,xu2021achieving,yang2022differentially,zhang2025dpzv,zhu2023pivodl},
an addition or removal
\citep{li2023differentially,peng2021differentially,ranbaduge2022differentially,wu2020privacy,zhao2022vertically},
or a metric-based or protocol-specific relation
\citep{jin2026secure,le2021fedxgboost,li2022opboost,wu2024practical,xie2024improving,zhang2025dptbvfl}.
The same granularity can meet several types of change: for example, the
fragment level is defined by replacement in HDP-VFL \citep{wang2020hybrid} and
by add/remove in clustering vertical DP \citep{li2023differentially}.

These two descriptions are frequently unspecified.  Many studies refer to the
protected unit as a record, a sample or an instance without specifying its
extension between parties
\citep{cao2026multicenter,gai2025adaptive,jin2026secure,madabushi2025opusvfl,mi2023flexible,ranbaduge2022differentially,tran2024differentially,wang2024feverless,wang2026privacyenhanced,wu2020privacy,zhao2022vertically};
others do not specify the elementary unit at all
\citep{chen2020vafl,le2021fedxgboost,liang2021selfsupervised,liao2025privacy,manna2026enhancing,mao2024secure}.
The type of change often remains implicit as well
\citep{cao2026multicenter,chen2020vafl,gai2025adaptive,liang2021selfsupervised,liao2025privacy,madabushi2025opusvfl,manna2026enhancing,mao2024secure,mi2023flexible,tran2024differentially,wang2024feverless,wang2026privacyenhanced}.
Few works state more than one unit of protection within a single analysis.
Xu et al. distinguish global and local guarantees \citep{xu2021achieving}.
PBM-VFL studies fragment- and user-level embedding privacy for its PBM secure
sum \citep{tran2026vertical}. Across such studies, protected units and adjacency
conventions differ, making the resulting guarantees difficult to compare.

\paragraph{Missing or partially observed users.}
The coverage of DP guarantees becomes more delicate when not every party
observes a user, as is common in VFL with alignment, partial overlap, or
missing features
\citep{yang2023surveyverticalfederatedlearning,khan2025structuredvfl,valdeira2025vertical}.
Several DP-VFL works accordingly consider non-common samples or missing
observations \citep{liang2021selfsupervised,liao2025privacy}, missing feature
blocks on the client side \citep{tang2025data}, or partial overlap in
multi-center medical scenarios
\citep{wang2026privacyenhanced,cao2026multicenter}. These works, however, treat
missingness mainly as a modeling or protocol constraint, rarely connecting it
to the formal coverage of the DP guarantee, which can depend on which parties
observe the user.

\paragraph{Split-VFL intermediate-representation releases.}
We focus on split-VFL protocols where the active party may jointly observe
intermediate representations of the same user. Some split-VFL works instead
target labels, gradients, updates, or model quantities
\citep{yang2022differentially,wu2024practical,wang2023unified,ranbaduge2022differentially,zhang2025dpzv,jin2026secure}.
Among works that directly perturb forward messages, a common experimental
baseline clips and noises local representations before transmission, as in
SS-VFNAS \citep{liang2021selfsupervised},
MFVFL \citep{liao2025privacy}, VFL-AFE \citep{mi2023flexible}, OPUS-VFL
\citep{madabushi2025opusvfl}, or the multi-center medical setting
\citep{cao2026multicenter}.  Others modify the split interface more deeply:
VAFL injects noise directly into the embedding network \citep{chen2020vafl},
and R3eLU perturbs activations and the backward signal \citep{mao2024secure}.

\paragraph{Scope of this work.}
Our audit makes these limits concrete (Table~\ref{tab:audit}). Of the 17 split-VFL entries,
14 do not address partially observed users. Among the 11 that release intermediate
representations, none states a user-level guarantee for the training transcript.
Five of the 11 need each party's embedding at the server, for concatenation, per-party
heads, attention or denoising
\citep{mi2023flexible,xie2024improving,cao2026multicenter,madabushi2025opusvfl,liao2025privacy},
which secure aggregation cannot provide; only the two PBM-based mechanisms combine the
embeddings by a sum \citep{tran2026vertical,tran2024differentially}, and three do not
specify the combination; the remaining one has two parties \citep{mao2024secure}.
The combined effect of protected units and release structures on privacy
calibration remains difficult to compare across DP-VFL studies. Rather than
proposing another DP mechanism, we provide a unified framework for analyzing
this effect in split-VFL. We define adjacency relations covering one or several
party contributions, including partially observed users, and compare lifting a
one-party guarantee with direct calibration for the joint change. We quantify
the calibration gap for aggregate-first protocols and those
requiring separate party-specific representations, such as
LASER-VFL~\citep{valdeira2025vertical}.

\section{Preliminaries and setting}

\subsection{Split VFL embedding release}
\label{sec:split-vfl-release}

In VFL, parties observe aligned users but hold different feature blocks.
We instantiate our framework for split-VFL, a common setting for neural-network VFL
\citep{yang2023surveyverticalfederatedlearning}. Unlike protocols exchanging gradients,
model updates, or encrypted statistics, split-VFL exposes per-user intermediate
representations at the split layer. These representations can retain rich local-feature
information while being needed for prediction, making DP protection challenging.

\pOneAdd{Let $M\ge2$ be the number of parties, $N\ge1$ the number of users, and
$\mathcal{P}:=\{1,\dots,M\}$ the set of parties.}
For each user $i\in\{1,\dots,N\}$ and party $m\in\mathcal{P}$, party $m$ holds a local
feature block $x_i^{(m)}$ and maps it to an embedding
$h_i^{(m)}=\phi_m(x_i^{(m)})\in\R^{d_m}$,
where $d_m$ is the embedding dimension.  The raw feature block stays local; the
privacy analysis concerns the representations that leave the parties.

\begin{linimpact}
The baseline release exposes the $M$ embeddings as separate blocks and lets the
server fuse them; concatenation preserves their party identities and is commonly used in split VFL
\citep{liu2022fedbcd}.
\pOneAdd{For a user observed at every party, the concatenated
representation is}
\[
\begin{aligned}
H_i &:= \bigoplus_{m=1}^{M}h_i^{(m)} = h_i^{(1)}\Vert\cdots\Vert h_i^{(M)}
\in \R^{\sum_{m=1}^M d_m},\\
\norm{H_i}_2^2 &= \sum_{m=1}^M \norm{h_i^{(m)}}_2^2 .
\end{aligned}
\]
We also consider the aggregate mean release, defined when $d_m=d$ for every $m$ by
$\bar h_i:=M^{-1}\sum_{m=1}^{M}h_i^{(m)}\in\R^d$; the server receives only its noised
version. {\color{black}Both release structures are special cases of the linear release framework studied in Section~6.}
\end{linimpact}

We write the embedding table as
{
\[
\begin{gathered}
D=(I,h),\qquad I\subseteq\{1,\dots,N\}\times\mathcal{P},\\
h_{i,m}=h_i^{(m)}\in\R^{d_m}\quad\forall(i,m)\in I.
\end{gathered}
\]
For any dataset $D=(I,h)$, $I$ is the set of user--party pairs whose fragments are present, and
$\mathcal{P}_i(D):=\{m\in\mathcal{P}:(i,m)\in I\}$
is the set of parties that observe user $i$. The complete table is the special case
$I=\{1,\dots,N\}\times\mathcal{P}$, equivalently
$\mathcal{P}_i(D)=\mathcal{P}$ for every $i$.
Presence is therefore attached to a user--party pair, as in VFL with missing features
\citep{valdeira2025vertical}. This representation covers both
complete and partially observed users.}
\subsection{DP tools used in the paper}

Differential privacy is always defined relative to an adjacency relation
$\sim$, which specifies the pairs of datasets $(D,D')$ that must be made hard
to distinguish.  In this paper, changing $\sim$ changes the protected unit: one
fragment, $k$ fragments, or a whole user.  This choice enters the analysis only
through the sensitivity used to calibrate the noise.

We use the Gaussian mechanism and the zero-concentrated DP (zCDP) accountant
\citep{bunsteinke2016}. Let $F$ be a deterministic release map from embedding tables to $\R^p$. For a fixed adjacency relation $\sim$, its $\ell_2$ sensitivity is
\[
\Delta_{\sim}(F):=\sup_{D\sim D'}\norm{F(D)-F(D')}_2 .
\]
The Gaussian release is
$\mathcal{M}_{\sigma}(D)=F(D)+\sigma\xi$, where $\xi\sim\mathcal{N}(0,I_p)$.
It satisfies $\rho$-zCDP with respect to $\sim$ whenever
\[
\rho=\frac{\Delta_{\sim}(F)^2}{2\sigma^2}.
\]
Two accounting rules are used below.  First, zCDP composes additively: if the
same user can affect $T$ releases, each costing $\rho$, the total cost is
$T\rho$.  Second, group privacy lifts a guarantee proved for one elementary
fragment change to a pair differing in $k$ fragments, at the generic cost
$k^2\rho$.

\section{Cross-Party Correlation-Aware Embedding Inversion (CCAEI)}

While cross-party embedding dependencies have been exploited for representation
estimation and backdoor defense \citep{kang2022fedcvt,cho2024vflip}, to our
knowledge, CCAEI is the first reconstruction attack in split VFL to exploit
statistical dependencies between embeddings of the same user across different
parties to recover a target party's private features.

\begin{figure}[H]
\centering
\includegraphics[width=0.95\columnwidth]{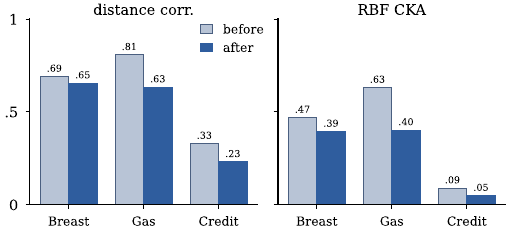}
\caption{\mdseries\textcolor{black}{\textbf{Dependence between the two parties before (raw features) and after encoding (clean embeddings)}, mean over three seeds.}}
\label{fig:dependence-summary}
\end{figure}

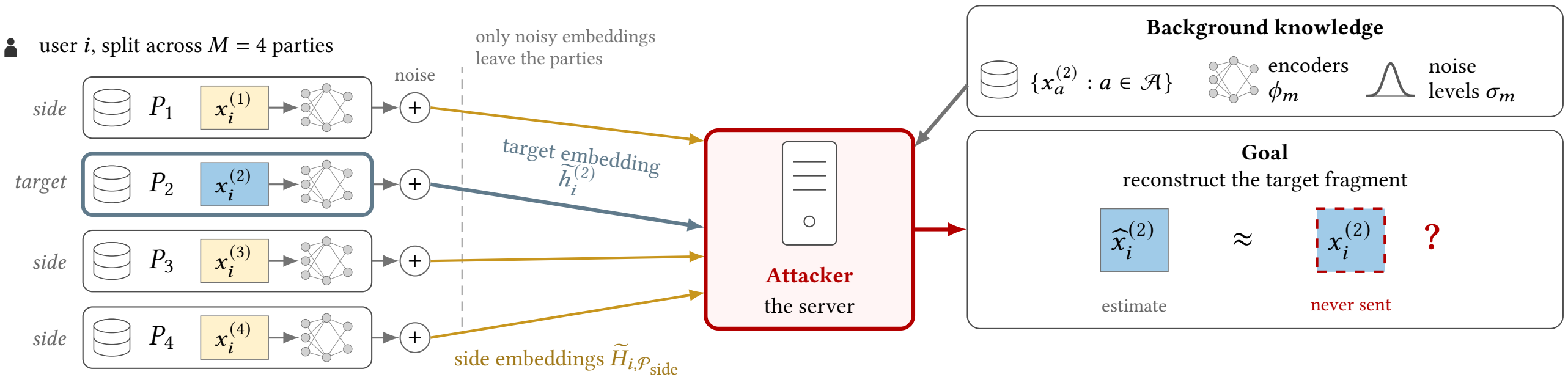
\begin{figure*}[t]
\centering
\definecolor{sidecol}{RGB}{200,150,30}
\colorlet{atkcol}{red!70!black}
\resizebox{\linewidth}{!}{%
\begin{tikzpicture}[x=1cm,y=1cm,>=Latex,
    flow/.style={-{Latex[length=1.8mm]},semithick,black!55},
    raw/.style={font=\footnotesize,inner sep=1.5pt,minimum width=0.75cm,
                minimum height=0.48cm,draw=adjgridline,line width=0.3pt},
    lbl/.style={font=\footnotesize,align=center}]

\vfluser{-0.8}{3.22}
\node[lbl,anchor=west] at (-0.6,3.22) {user $i$, split across $M=4$ parties};
\foreach \m/\y/\col/\role in {1/2.55/adjrowfill/side,2/1.7/adjchangefill/target,
                               3/0.85/adjrowfill/side,4/0.0/adjrowfill/side}{%
  \draw[rounded corners=3pt,draw=black!70] (0,{\y-0.34}) rectangle (3.2,{\y+0.34});
  \vfldb{0.32}{\y}
  \node[font=\normalsize\bfseries] at (0.88,\y) {$P_{\m}$};
  \node[raw,fill=\col] (x\m) at (1.68,\y) {$x_i^{(\m)}$};
  \begin{scope}[shift={(2.7,\y)},scale=0.78]\vflnet{0}{0}\end{scope}
  \draw[flow] (x\m.east) -- (2.4,\y);
  \node[font=\footnotesize\itshape,text=black!60,anchor=east] at (-0.08,\y) {\role};
  \node[circle,draw=black!60,inner sep=0pt,minimum size=0.33cm,font=\footnotesize]
    (n\m) at (3.68,\y) {$+$};
  \draw[flow] (3.2,\y) -- (n\m.west);
}
\draw[rounded corners=3pt,draw=vflaccent,very thick] (0,1.36) rectangle (3.2,2.04);
\node[font=\scriptsize,text=black!60] at (3.68,2.92) {noise};

\draw[densely dashed,black!40] (4.2,0.12) -- (4.2,3.0);
\node[font=\scriptsize,text=black!55,align=left,anchor=west] at (4.24,3.2)
  {only noisy embeddings\\leave the parties};
\foreach \m/\ty in {1/2.18,3/0.9,4/0.5}{%
  \draw[-{Latex[length=1.8mm]},thick,sidecol] (n\m.east) -- (6.9,\ty);}
\draw[-{Latex[length=2mm]},very thick,vflaccent] (n2.east) -- (6.9,1.22);
\node[font=\footnotesize,text=vflaccent,align=center,inner sep=0pt,rotate=-8]
  at (5.5,1.84) {target embedding\\[-2pt]
  $\widetilde h_i^{(2)}$};
\node[font=\footnotesize,text=sidecol!80!black,anchor=west] at (4.0,-0.24)
  {side embeddings $\widetilde H_{i,\mathcal P_{\mathrm{side}}}$};

\begin{scope}[xshift=0.9cm]
\draw[rounded corners=4pt,draw=atkcol,very thick,fill=red!4] (6.0,0.1) rectangle (8.3,2.3);
\begin{scope}[shift={(7.15,1.6)},scale=1.3]\vflserver{0}{0}\end{scope}
\node[font=\footnotesize\bfseries,text=atkcol] at (7.15,0.7) {Attacker};
\node[lbl] at (7.15,0.36) {the server};

\draw[rounded corners=4pt,draw=black!70] (8.9,2.45) rectangle (15.5,3.68);
\node[font=\footnotesize\bfseries] at (12.2,3.42) {Background knowledge};
\vfldb{9.25}{2.86}
\node[lbl,align=left,anchor=west] at (9.47,2.86)
  {$\{x_a^{(2)}:a\in\mathcal A\}$};
\begin{scope}[shift={(11.85,2.86)},scale=0.75]\vflnet{0}{0}\end{scope}
\node[lbl,align=left,anchor=west] at (12.12,2.86) {encoders\\$\phi_m$};
\draw[black!40] (13.32,2.68) -- (13.86,2.68);
\draw[thick,black!65,domain=-0.27:0.27,samples=40,smooth]
  plot ({13.59+\x},{2.68+0.36*exp(-(\x/0.1)^2)});
\node[lbl,align=left,anchor=west] at (13.9,2.86) {noise\\levels $\sigma_m$};
\draw[-{Latex[length=2mm]},very thick,black!55] (8.9,2.8) -- (8.3,2.1);

\draw[-{Latex[length=2.2mm]},very thick,atkcol] (8.3,1.2) -- (8.9,1.2);
\draw[rounded corners=4pt,draw=black!70] (8.9,0.1) rectangle (15.5,2.3);
\node[font=\footnotesize\bfseries] at (12.2,2.06) {Goal};
\node[lbl] at (12.2,1.73) {reconstruct the target fragment};
\node[raw,fill=adjchangefill,font=\normalsize,minimum height=0.7cm,align=center] at (10.75,1.08)
  {$\widehat x_i^{(2)}$};
\node[font=\Large] at (11.95,1.08) {$\approx$};
\node[raw,fill=adjchangefill,font=\normalsize,minimum height=0.7cm,
      draw=atkcol,dashed,thick,align=center] at (13.15,1.08)
      {$x_i^{(2)}$};
\node[font=\LARGE\bfseries,text=atkcol] at (14.05,1.12) {?};
\node[font=\scriptsize,text=black!60] at (10.75,0.36) {estimate};
\node[font=\scriptsize,text=atkcol] at (13.15,0.36) {never sent};
\end{scope}
\path (17.35,1.0);
\end{tikzpicture}}
\caption{\mdseries\textbf{Threat model of Section~\ref{sec:cross-fragment-attack}.} Only noised embeddings
leave the parties; the server (a) uses its knowledge (b) to reconstruct the target
fragment (c) ($m^\star=2$).}
\label{fig:threat-model}
\end{figure*}

\hypertarget{sec:cross-fragment-attack}{}
\subsection{Cross-fragment inference attack}
\label{sec:cross-fragment-attack}

\begin{figure}[tb]
\centering
\includegraphics[width=0.8\linewidth]{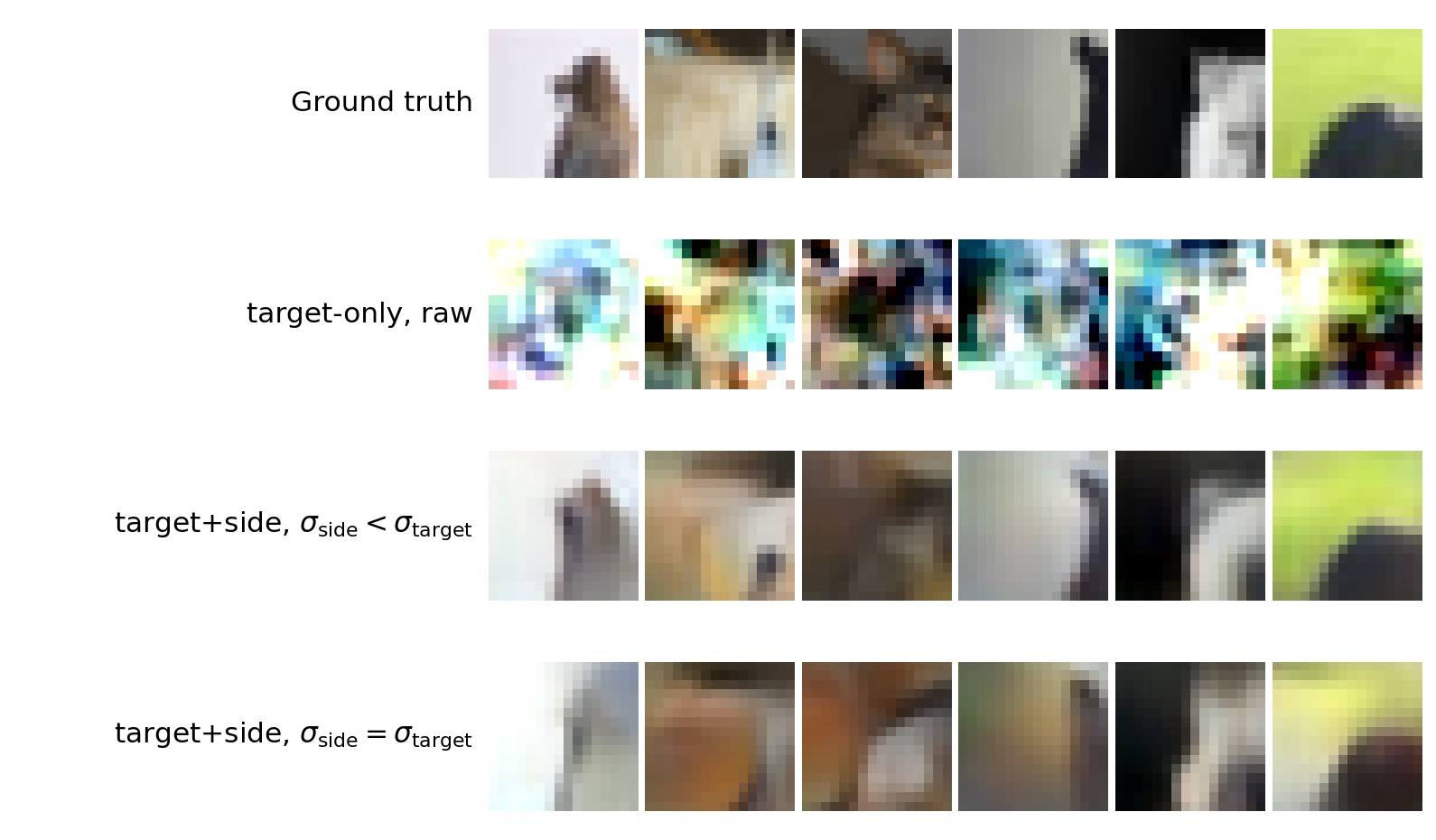}
\caption{\mdseries\textbf{CIFAR-10 inversion on test images} (\texttt{layer2}). $\sigma$ is the standard deviation of the Gaussian noise added to an embedding before release: $\sigma_{\mathrm{target}}$ for the target party, $\sigma_{\mathrm{side}}$ for the other parties.}
\label{fig:attack-cifar-recon}
\end{figure}

In this section, we investigate cross-fragment inference on three
tabular datasets: Breast Cancer (medical measurements)~\cite{wolberg1993breast},
Gas Sensor (sensor readings)~\cite{vergara2012gas}, and Credit Card
(financial and demographic attributes)~\cite{yeh2009credit}.
Although not all attributes are inherently sensitive, these datasets
represent domains where similar information may require privacy
protection. Each dataset is vertically partitioned between two
parties using VertiBench~\cite{wu2024vertibench} with $\beta=0$, the
lowest-correlation partition, which is the hardest setting for the attacker.
We focus on tabular data as they better reflect realistic VFL scenarios, where parties hold distinct, potentially sensitive attributes of the same user. CIFAR-10 provides a complementary evaluation on image data (Figure~\ref{fig:attack-cifar-recon} and Appendix~\ref{app:attack-detail}).

\paragraph{Cross-fragment dependence after encoding.}
Although fragments of the same user may be statistically dependent,
in split VFL the server observes only their representations.
We therefore examine whether these dependencies persist after local
encoding. We use distance correlation to measure statistical
dependence between the representations of the two parties, and RBF
CKA to assess the global alignment of their similarity structures
across users. Both metrics range from 0 to 1, with higher values
indicating stronger dependence or alignment, respectively.
We compute these metrics before and after encoding on Breast Cancer,
Gas Sensor, and Credit Card, using the same vertical partitions as
in the reconstruction experiments.

The results (Figure~\ref{fig:dependence-summary}) show that cross-fragment dependencies persist
after encoding across all three datasets, albeit to varying degrees.
They remain particularly pronounced on Breast Cancer and Gas Sensor,
and are weaker on Credit Card. Local encoding thus preserves some
of the statistical dependencies present in the original data,
which we seek to exploit in the following attack.

\subsubsection{Attack model and correlated prior}
\begingroup\hyphenpenalty=10000\exhyphenpenalty=10000

\paragraph{Attack model.}
Figure~\ref{fig:threat-model} summarizes the setting.
We now describe how a strong attacker can exploit these correlations. Let
$m^\star\in\mathcal{P}$ be a target party, and let $i\in\{1,\dots,N\}$ be a user.
We consider a scenario where an attacker tries to recover a target fragment
$x_i^{(m^\star)}$ from
\[
h_i^{(m^\star)}=\phi_{m^\star}(x_i^{(m^\star)}).
\]
\paragraph{Threat model.}
The attacker is a strong honest-but-curious server: it follows the protocol, knows the
noise levels, and seeks to reconstruct the target fragment. It observes the released noised
embeddings from all parties, but never raw fragments from the side parties. For the target
party $m^\star$, it knows the raw fragments $\{x_a^{(m^\star)}:a\in\mathcal A\}$ of the
auxiliary users $\mathcal A\subseteq\{1,\dots,N\}\setminus\{i\}$, following the UIFV
setup~\citep{yang2024uifv}. Let
$\mathcal P_{\mathrm{side}}\subseteq\mathcal{P}\setminus\{m^\star\}$ be the set of parties
publishing side embeddings for the same user. For every party $m$, let
\[
\widetilde h_i^{(m)}:=h_i^{(m)}+\sigma_m\xi_i^{(m)}\in\mathbb R^{d_m},
\qquad \xi_i^{(m)}\sim\mathcal N(0,I_{d_m}),
\]
denote its noised embedding, where the noise variables are independent. Set
\[
\widetilde H_{i,\mathcal P_{\mathrm{side}}}:=
\bigoplus_{j\in\mathcal P_{\mathrm{side}}}\widetilde h_i^{(j)}.
\]
We use $\sigma_{m^\star}$ for the target and set
$\sigma_j=\sigma_{\mathcal P_{\mathrm{side}}}$ for every $j\in\mathcal P_{\mathrm{side}}$.
Using the target encoder, the attacker computes clean target embeddings from the raw target fragments of the auxiliary users. Together with their released noised target and side embeddings, these provide supervision to train the decoder and correlated prior. For
the attacked user $i$, the attacker observes only the noised embeddings
$\widetilde h_i^{(m^\star)}$ and $\widetilde H_{i,\mathcal P_{\mathrm{side}}}$.

The raw target fragment
$x_i^{(m^\star)}$ is never observed by the attacker.

Figure~\ref{fig:dependence-summary} shows that correlations between data can persist after
encoding.  Therefore, $h_i^{(m^\star)}$ and $H_{i,\mathcal P_{\mathrm{side}}}$ might remain
strongly correlated, allowing an attacker to leverage $H_{i,\mathcal P_{\mathrm{side}}}$ to
improve the recovery of $x_i^{(m^\star)}$ from $h_i^{(m^\star)}$. We propose
the following attack to show how this can be done.

\paragraph{Two-stage attack.}
The attack learns two maps from the auxiliary users. First, a decoder $g_\theta$ maps a
clean target embedding to its target fragment. Second, a correlated prior $q_\psi$ learns
to estimate a clean target embedding from its noised target and side embeddings:
\[
\begin{aligned}
q_\psi&:\R^{d_{m^\star}}\times\prod_{j\in\mathcal P_{\mathrm{side}}}\R^{d_j}
\to\R^{d_{m^\star}},\\
\psi^\star&=\arg\min_\psi\sum_{a\in\mathcal A}
\big\|q_\psi(\widetilde h_a^{(m^\star)},\widetilde H_{a,\mathcal P_{\mathrm{side}}})
-h_a^{(m^\star)}\big\|_2^2.
\end{aligned}
\]
At inference time, the correlated prior is used first to estimate the clean target
embedding from the released embeddings; the decoder then maps this estimate to the
target reconstruction:
\[
(\widetilde h_i^{(m^\star)},\widetilde H_{i,\mathcal P_{\mathrm{side}}})
\xrightarrow{q_\psi}\widehat h_i^{(m^\star)}
\xrightarrow{g_\theta}\widehat x_i^{(m^\star)}.
\]
\noindent The full procedure is given as Algorithm~\ref{alg:cross-fragment-attack} in
Appendix~\ref{app:impl}.

To isolate the contribution of side embeddings, we follow the same two-stage attack but train the prior $q_\psi$ on auxiliary users to map $\widetilde h_a^{(m^\star)}$ to $h_a^{(m^\star)}$ (instead of using $(\widetilde h_a^{(m^\star)},\widetilde H_{a,\mathcal P_{\mathrm{side}}})$ as input). The same decoder $g_\theta$ is then applied to the denoised target embedding. This ensures that any improvement over the target-only baseline reflects the contribution of side embeddings rather than that of denoising itself.

\endgroup

\begin{table}[H]
\begingroup\color{black}
\centering\footnotesize\setlength{\tabcolsep}{4pt}
\caption{\textcolor{black}{\textbf{Target-feature reconstruction with unprotected side embeddings ($\varepsilon_{\mathcal P_{\mathrm{side}}}=\infty$).} \mdseries Results use the lowest-correlation split ($\beta=0$) and are averaged over three seeds ($\delta=10^{-5}$). Extended results are reported in Table~\ref{tab:attack-feat}.}}
\label{tab:attack-feat-summary}
\resizebox{\columnwidth}{!}{\begin{tabular}{@{}lccccccc@{}}\toprule
 & & \multicolumn{2}{c}{$\varepsilon_{\mathrm{target}}=4$} & \multicolumn{2}{c}{$\varepsilon_{\mathrm{target}}=16$} & \\
\cmidrule(lr){3-4}\cmidrule(lr){5-6}
Dataset, feature & \shortstack{raw\\$R^2$} & \shortstack{target-\\only} & \shortstack{target\\+side} & \shortstack{target-\\only} & \shortstack{target\\+side} & \shortstack{side-\\only}\\
\midrule
\multicolumn{7}{@{}l}{\textit{Strong dependence on the other party}}\\
Breast Cancer, \texttt{mean\_radius} & $0.88$ & $0.03$ & $0.49$ & $0.29$ & $0.54$ & $0.49$\\
Credit Card, \texttt{LIMIT\_BAL} & $0.27$ & $-0.05$ & $0.25$ & $0.03$ & $0.28$ & $0.23$\\
Gas Sensor, sensor 16, decay transient & $1.00$ & $-0.10$ & $0.81$ & $-0.04$ & $0.84$ & $0.84$\\
\midrule
\multicolumn{7}{@{}l}{\textit{Weak dependence on the other party}}\\
Breast Cancer, \texttt{mean\_texture} & $0.41$ & $0.02$ & $0.28$ & $0.14$ & $0.30$ & $0.28$\\
Credit Card, \texttt{AGE} & $0.01$ & $-0.11$ & $-0.08$ & $-0.08$ & $-0.07$ & $-0.10$\\
Gas Sensor, sensor 2, norm.\ $\Delta R$ & $0.12$ & $-0.27$ & $0.08$ & $-0.30$ & $0.21$ & $0.13$\\
\bottomrule
\end{tabular}}
\endgroup
\end{table}

\paragraph{Side embeddings help reconstruction.}
When the target embedding is strongly perturbed, the representations
released by other parties can become a major source of information
for reconstruction. At $\varepsilon_{\text{target}}=4$, incorporating
side embeddings increases $R^2$ from 0.03 to 0.49 for the tumour radius
on Breast Cancer, from $-0.10$ to 0.81 on Gas Sensor, and from $-0.05$
to 0.25 for the credit limit on Credit Card
(Table~\ref{tab:attack-feat-summary}). For features weakly dependent on
the other party, the gain is smaller, and vanishes for \texttt{AGE}.

In all three cases, comparable reconstruction performance is
achieved using side embeddings alone. Perturbing the target
embedding may thus have a limited effect on reconstruction,
even when it is effective against target-only attacks.
Since these results are obtained with unprotected side embeddings,
we next examine how their protection levels affect reconstruction.

\begin{table}[H]
\begingroup\color{black}
\centering\footnotesize\setlength{\tabcolsep}{2pt}
\caption{\textcolor{black}{\textbf{Single-feature reconstruction under varying side protection.} \mdseries Results use the lowest-correlation split ($\beta=0$), cover $\varepsilon_{\mathrm{target}}\in\{4,16,64\}$, and are averaged over three seeds ($\delta=10^{-5}$). Parentheses give unprotected side-only $R^2$ averaged over $\varepsilon_{\mathrm{target}}$.}}
\label{tab:attack-feat}
\resizebox{\columnwidth}{!}{\begin{tabular}{@{}llcccc@{}}\toprule
 & & \multicolumn{1}{c}{target-only} & \multicolumn{3}{c}{target+side} \\
\cmidrule(lr){3-3}\cmidrule(lr){4-6}
feature & $\varepsilon_{\mathrm{target}}$ & denoised & \shortstack{$\varepsilon_{\mathcal P_{\mathrm{side}}}$\\$=\infty$} & \shortstack{$\varepsilon_{\mathcal P_{\mathrm{side}}}$\\$=4\varepsilon_{\mathrm{target}}$} & \shortstack{$\varepsilon_{\mathcal P_{\mathrm{side}}}$\\$=\varepsilon_{\mathrm{target}}$} \\ \midrule
\multicolumn{6}{@{}l}{\textit{Breast Cancer, $R^2$}}\\
mean\_radius (0.49) & $4$ & $0.03$ & $0.49$ & $0.16$ & $0.04$ \\
 & $16$ & $0.29$ & $0.54$ & $0.40$ & $0.34$ \\
 & $64$ & $0.57$ & $0.65$ & $0.59$ & $0.59$ \\
\midrule
\multicolumn{6}{@{}l}{\textit{Credit Card, $R^2$}}\\
LIMIT\_BAL (0.23) & $4$ & $-0.05$ & $0.25$ & $-0.03$ & $-0.05$ \\
 & $16$ & $0.03$ & $0.28$ & $0.11$ & $0.03$ \\
 & $64$ & $0.24$ & $0.37$ & $0.33$ & $0.27$ \\
\midrule
\multicolumn{6}{@{}l}{\textit{Gas Sensor, $R^2$}}\\
sensor 16, decay transient (0.84) & $4$ & $-0.10$ & $0.81$ & $-0.05$ & $-0.09$ \\
 & $16$ & $-0.04$ & $0.84$ & $0.34$ & $0.04$ \\
 & $64$ & $0.28$ & $0.86$ & $0.72$ & $0.55$ \\
\bottomrule\end{tabular}}
\endgroup
\end{table}

\paragraph{Heterogeneous fragment protection.}
We fix the privacy budget of the target fragment and vary that of the
other fragments. We run the \emph{target+side} attack, which
reconstructs $x_i^{(m^\star)}$ from $\widetilde{h}_i^{(m^\star)}$ and
$\widetilde{H}_{i,\mathcal{P}_{\mathrm{side}}}$, with the side embeddings
unprotected, protected at $4\varepsilon_{\mathrm{target}}$, and protected at
$\varepsilon_{\mathrm{target}}$. For reference, the \emph{side-only} attack,
which uses only $\widetilde{H}_{i,\mathcal{P}_{\mathrm{side}}}$ with
unprotected side embeddings, is given in parentheses.

As expected, weaker protection of the other fragments improves
reconstruction of the target fragment (Table~\ref{tab:attack-feat}). On Breast Cancer,
at $\varepsilon_{\text{target}}=16$, the $R^2$ for \texttt{mean\_radius}
reaches 0.40 when the side parties have a privacy budget four times
that of the target, compared to 0.34 under equal budgets and 0.29
using the target embedding alone. Gas Sensor exhibits a similar
trend, while the effects are more modest on Credit Card.

Heterogeneous protection levels thus allow an attacker to exploit
less protected fragments to infer information about more strongly
protected ones. In our experiments, this risk can persist even under
equal privacy budgets, although to a lesser extent. Fragment-level DP
constrains the effect of changing one fragment while keeping the
others fixed, but does not provide the same guarantee for joint
changes across parties. This motivates the study of joint privacy
guarantees in VFL.

\begin{figure*}[t]
\centering
\resizebox{0.9\textwidth}{!}{%
\begin{tikzpicture}[x=0.95cm,y=0.6cm,>=Latex]
  \begin{scope}[shift={(0,-3.1)}]\adjentries\adjgrid\adjlabels{D}\end{scope}
  \draw[-{Latex[length=2mm]},semithick] (4.3,-1.6) -- (5.05,-1.6);
  \node[font=\small\bfseries,rotate=90] at (5.55,1.5)  {Replacement};
  \node[font=\small\bfseries,rotate=90] at (5.55,-4.7) {Add/remove};
  \begin{scope}[shift={(6.7,0)}]\adjpanel{D'}{2}{h'}
    \node[font=\normalsize] at (2,-1.0) {$D\sim_{\mathrm{frag}}D'\ \text{ with }\ m^\star=2$};\end{scope}
  \begin{scope}[shift={(11.9,0)}]\adjpanel{D'}{2,3}{h'}
    \node[font=\normalsize] at (2,-1.0) {$D\sim^{\mathrm{rep}}_{S}D'\ \text{ with }\ S=\{2,3\}$};\end{scope}
  \begin{scope}[shift={(17.1,0)}]\adjpanel{D'}{1,2,3,4}{h'}
    \node[font=\normalsize] at (2,-1.0) {$D\sim_{\mathrm{usr}}D',\ \text{ so }\ S=\mathcal{P}$};\end{scope}
  \begin{scope}[shift={(6.7,-6.2)}]\adjpanelvoid{D'}{2}
    \node[font=\normalsize] at (2,-1.0) {$D\sim^{\pm}_{\mathrm{frag}}D'\ \text{ with }\ m^\star=2$};\end{scope}
  \begin{scope}[shift={(11.9,-6.2)}]\adjpanelvoid{D'}{2,3}
    \node[font=\normalsize] at (2,-1.0) {$D\sim^{\pm}_{S}D'\ \text{ with }\ S=\{2,3\}$};\end{scope}
  \begin{scope}[shift={(17.1,-6.2)}]\adjpanelvoid{D'}{1,2,3,4}
    \node[font=\normalsize] at (2,-1.0) {$D\sim^{\pm}_{\mathrm{usr}}D',\ \text{ so }\ S=\mathcal{P}$};\end{scope}
\end{tikzpicture}}
\caption{\mdseries\textbf{Six adjacency relations on embedding table $D$} ($M=4$). Rows are users and
columns are parties; for $i^\star$, \swatch{adjrowfill} marks the affected row and
\swatch{adjchangefill} the changing fragments. Primes denote replacement; dashed cells absence.}
\label{fig:adj}
\end{figure*}
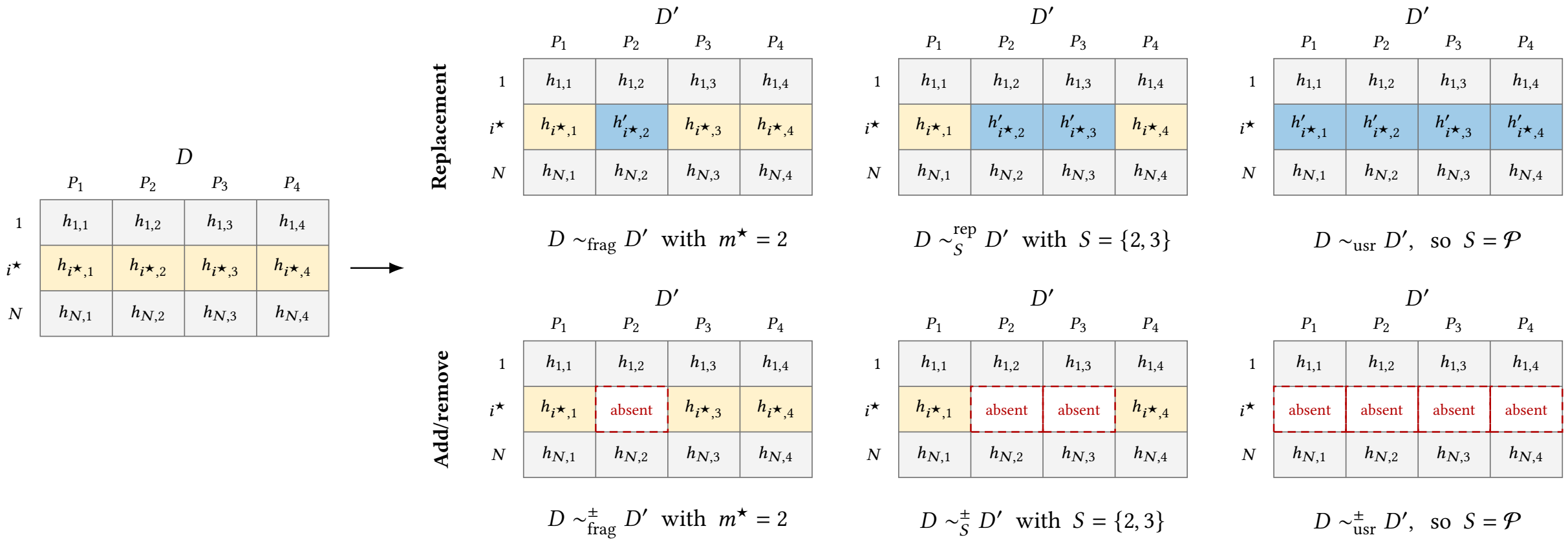

\paragraph{\textnormal{\textbf{Relevance of embedding-level DP against inversion attacks.}}}
In the considered threat model, the attacker observes only the released embeddings rather than the raw data and attempts to reconstruct the underlying features using these embeddings and prior knowledge. Embedding-level differential privacy bounds the distinguishability of releases associated with neighboring embeddings. Since an inversion attack constitutes a post-processing of these releases, for fixed auxiliary information, it cannot increase their distinguishability. Consequently, the distributions of the resulting reconstructions inherit the same indistinguishability guarantee. Embedding-level DP is therefore directly relevant to inversion attacks, even when its guarantees cannot be extended to the original training data. While this does not preclude accurate reconstruction based on prior knowledge, it formally limits the additional distinguishing power that an attacker can derive from the released representations.

\hypertarget{sec:adj}{}
\section{Privacy scope and adjacency relations}

\pOneAdd{Recall that $\mathcal{P}=\{1,\dots,M\}$ is the set of parties.}
For every non-empty subset $S\subseteq\mathcal{P}$, we define adjacency relations involving the
fragments of a single user and the parties indexed by $S$.

\subsection{Replacement adjacencies}

\pOneAdd{For replacement adjacencies, the presence set is fixed: the same
user--party pairs are present in both datasets.}

\begin{definition}[Exact $S$-replacement adjacency $\sim^{\mathrm{rep}}_S$]
\pOneAdd{Let $D=(I,h)$, $D'=(I',h')$, and let
$S\subseteq\mathcal{P}$, $S\neq\varnothing$.} We write
$D\sim^{\mathrm{rep}}_S D'$
\pOneAdd{if and only if $I=I'$ and there exists a user
$i^\star\in\{1,\dots,N\}$ such that $S\subseteq\mathcal{P}_{i^\star}(D)$ and}
{%
\[
h_{i,m}=h'_{i,m}\ \ \forall(i,m)\in I\setminus(\{i^\star\}\times S),\qquad
h_{i^\star,m}\neq h'_{i^\star,m}\ \ \forall m\in S.
\]
The set of fragments that actually change is thus exactly $\{i^\star\}\times S$,
while every other present fragment and the presence set remain unchanged.}
\end{definition}

\begin{definition}[Fragment- and user-level replacement, $\sim_{\mathrm{frag}}$ and $\sim_{\mathrm{usr}}$]
The two ends of the family:
\[
\begin{gathered}
D\sim_{\mathrm{frag}}D' \iff \exists\,m^\star\in\mathcal{P}:\
D\sim^{\mathrm{rep}}_{\{m^\star\}}D',\\
D\sim_{\mathrm{usr}}D' \iff D\sim^{\mathrm{rep}}_{\mathcal{P}}D'.
\end{gathered}
\]
Fragment- and user-level replacement change exactly one or all $M$ fragments
of one user, respectively.
\end{definition}

\pOneAdd{The notation $\sim_{\mathrm{usr}}$ therefore applies to a complete user,
for which $\mathcal{P}_{i^\star}(D)=\mathcal{P}$. For a partially observed user,
the corresponding user-level replacement scope is
$\sim^{\mathrm{rep}}_{\mathcal{P}_{i^\star}(D)}$.}

The three relations are drawn in Figure~\ref{fig:adj}; unless a superscript
$\pm$ is shown, the notation below refers to replacement adjacency.

\subsection{Add/remove adjacencies}

\pOneAdd{For add/remove adjacencies, we use the representation $D=(I,h)$
defined in Section~\ref{sec:split-vfl-release}. Here $I\triangle I'$ is the symmetric difference
of the two presence sets.}
\begin{definition}[Exact $S$-add/remove adjacency $\sim^{\pm}_S$]
Let $ S\subseteq\mathcal{P}$, $S \neq \varnothing$. We write
$D\sim^{\pm}_S D'$
\pOneAdd{where $D=(I,h)$ and $D'=(I',h')$. We have adjacency if and only if
there exists a user $i^\star\in\{1,\dots,N\}$ such that}
\[
I\triangle I'=\{i^\star\}\times S,\qquad
h_{i,m}=h'_{i,m}\ \ \forall(i,m)\in I\cap I'.
\]
\pOneAdd{The second asks that all fragments present in both datasets be identical, and
that the change have a single direction, either
$\{i^\star\}\times S\subseteq I\setminus I'$ (removal) or
$\{i^\star\}\times S\subseteq I'\setminus I$ (addition).} Exactly the fragments of
user $i^\star$ indexed by $S$ are thus jointly added or jointly removed, and every other
fragment remains unchanged.
\end{definition}

\begin{definition}[Fragment- and user-level add/remove, $\sim^{\pm}_{\mathrm{frag}}$ and $\sim^{\pm}_{\mathrm{usr}}$]
The two ends of the family:
\[
\begin{gathered}
D\sim^{\pm}_{\mathrm{frag}}D' \iff \exists\,m^\star\in\mathcal{P}:\
D\sim^{\pm}_{\{m^\star\}}D',\\
D\sim^{\pm}_{\mathrm{usr}}D' \iff D\sim^{\pm}_{\mathcal{P}}D'.
\end{gathered}
\]
Equivalently, exactly one fragment of one user is added or removed, and all $M$ fragments
of one user are jointly added or jointly removed.
\end{definition}

Having defined the scope of protection, we examine how it affects noise calibration across release structures.

\section{Sensitivity and calibration}

This section compares two ways of obtaining a guarantee for the joint change of $k$
fragments of one user:
\[
\begin{aligned}
\text{one fragment}
&\xrightarrow[\text{group privacy}]{\text{Route A: calibrate}}
\text{$k$-fragment DP}\\
\text{vs.}\quad
\text{$k$ fragments}
&\xrightarrow{\text{Route B: calibrate directly}}
\text{$k$-fragment DP}.
\end{aligned}
\]
\paragraph{Why compare the two routes?}
Most split-VFL mechanisms reviewed in Section~2 state their guarantee at the fragment level only, whereas correlated fragments motivate protecting joint changes (Section~4). From a published guarantee, Route~A is the generic way to obtain such protection. Route~B, in contrast, requires a mechanism-specific analysis of the sensitivity to a joint change across fragments. {\color{black}Comparing the two routes thus measures the cost of relying on fragment-level guarantees. For linear releases, this cost depends on both how contributions are combined and heterogeneity in party sensitivities: the noise ratio ranges from $1$ to $\sqrt{k}$ at equal effective party sensitivities, with mean aggregation and concatenation attaining the respective bounds, and can approach $k$ under strong sensitivity heterogeneity.}

\subsection{Sensitivity bounds for multi-fragment changes}

\begingroup

\pOneAdd{Let $F$ be measurable. For a replacement pair
$D=(I,h)$ and $D'=(I',h')$ satisfying $D\sim^{\mathrm{rep}}_S D'$, we have
$\mathcal{P}_i(D)=\mathcal{P}_i(D')$ for every user $i$. We measure the input distance on the
fragments indexed by $S\subseteq\mathcal{P}_i(D)$ through the restricted user
representations:}
{%
\[
H_{i,S}:=\bigoplus_{m\in S}h_{i,m},\qquad
H'_{i,S}:=\bigoplus_{m\in S}h'_{i,m},\qquad
\norm{H_{i,S}}_2^2=\sum_{m\in S}\norm{h_{i,m}}_2^2 .
\]
For a complete user, $H_{i,\mathcal{P}}=H_i$; for $S=\{m\}$,
$H_{i,S}=h_{i,m}$.}
If $D\sim^{\mathrm{rep}}_{S}D'$, only the fragments of user $i^\star$ indexed by $S$ differ, and we set
\[
\norm{D-D'}_{S,\mathrm{rep}}
:=\norm{H_{i^\star,S}-H_{i^\star,S}'}_2
=\sqrt{\sum_{m\in S}\norm{h_{i^\star}^{(m)}-h_{i^\star}'^{(m)}}_2^2}.
\]
The fragment-level and user-level distances are the two ends of this family, obtained for
$S=\{m^\star\}$ and $S=\mathcal{P}$: $\norm{D-D'}_{\mathrm{frag}}$ is the norm of a single
fragment difference, $\norm{D-D'}_{\mathrm{usr}}$ that of the whole row.

\begin{linimpact}
\textbf{Assumption 1 (Lipschitz release).} For every replacement pair $D\sim^{\mathrm{rep}}_{S}D'$, the release $F$ satisfies
\[
\norm{F(D)-F(D')}_2\le L_{S,\mathrm{rep}}\norm{D-D'}_{S,\mathrm{rep}},
\]
where $L_{S,\mathrm{rep}}\in\mathbb{R}_{\geq0}$ is the smallest constant for which this inequality holds.
We keep $L_{S,\mathrm{rep}}$ explicit, as it may vary with $|S|$.
\end{linimpact}

\hypertarget{sec:clip}{}
Without clipping, $\Delta_{\sim}(F)$ is unbounded and the Gaussian
mechanism cannot be calibrated; we therefore assume clipping in every result below.

\textbf{Assumption 2 (Embedding clipping).} For each party $m$, $t_m\in\mathbb{R}_{>0}$ is the clipping threshold of its released embedding, and
\[
\norm{h_i^{(m)}}_2\le t_m\qquad\text{for every }i,m.
\]

\hypertarget{sec:sens}{}
We extend the sensitivity analysis to changes involving $k$ parties.
For $k\in\{1,\dots,M\}$, define the $k$-party replacement adjacency as the union of the
fixed-subset relations of size $k$,
\[
{\sim^{\mathrm{rep}}_{(k)}}:=\bigcup_{\substack{S\subseteq\mathcal{P}\\ |S|=k}}{\sim^{\mathrm{rep}}_{S}} ,
\]
so that $D\sim^{\mathrm{rep}}_{(k)}D'$ means that the fragments of exactly $k$ parties are
replaced, for one user. The parenthesis keeps the size apart from a subset:
$\sim^{\mathrm{rep}}_{(2)}$ is not $\sim^{\mathrm{rep}}_{\{2\}}$.

We define
{
\[
\begin{gathered}
\Delta_{S,\mathrm{rep}}(F):=\sup_{D\sim^{\mathrm{rep}}_{S}D'}\norm{F(D)-F(D')}_2 ,\\
\Delta_{k,\mathrm{rep}}(F):=\sup_{D\sim^{\mathrm{rep}}_{(k)}D'}\norm{F(D)-F(D')}_2 ,
\end{gathered}
\]}
Writing $t_{(1)}\ge\cdots\ge t_{(M)}$ for the thresholds in
decreasing order, set
{
\[
L_{k,\mathrm{rep}}:=\max_{|S|=k}L_{S,\mathrm{rep}},
\qquad
\tau_k:=\max_{|S|=k}\sqrt{\sum_{m\in S}t_m^2}=\sqrt{\sum_{j=1}^{k}t_{(j)}^2} .
\]}
At equal thresholds $t_m=t$ this is $\tau_k=\sqrt{k}\,t$, the form used in the tables
below.

\begin{linimpact}
\begin{lemma}[Sensitivity under $k$-party replacement]
\label{lem:sens-rep}
\rmk{Under Assumptions 1 and 2, for every $k\in\{1,\dots,M\}$,}
\[
\Delta_{k,\mathrm{rep}}(F)\le 2L_{k,\mathrm{rep}}\,\tau_k .
\]
\end{lemma}

\begin{proof}
A supremum over a finite union is a maximum of suprema, and clipping bounds each
term. Full derivation in Appendix~\ref{app:sens-rep}.
\end{proof}
\end{linimpact}

\begin{linproofadd}
\color{black}
The preceding Lipschitz analysis applies to arbitrary releases and yields generic sensitivity bounds. For the structured subclass of linear releases, however, we can characterize the sensitivity exactly, eliminating the potential looseness of generic Lipschitz calibration.

\bigskip
{\color{black}Beyond the concatenation and mean releases introduced in Section~\ref{sec:split-vfl-release}, existing VFL protocols also rely on weighted embedding aggregation and party-specific linear transformations followed by summation \cite{wang2025pravfed,cai2023secure}.} Such local linear projections are also discussed as an architectural alternative in LASER-VFL \cite[Appendix A.2]{valdeira2025vertical}. We therefore analyze general linear release maps below.

We now consider linear releases of the form
\[
F(H_i)=\sum_{m=1}^{M}A_mh_{i,m},
\]
where each fixed matrix $A_m\in\mathbb{R}^{p\times d_m}$ maps the
embedding of party $m$ into a common output space of dimension $p$. The embedding
domain is the Cartesian product of the clipping balls
$\norm{h_{i,m}}_2\leq t_m$, with $t_m>0$. Absent fragments are
represented by zero vectors.

Both release structures introduced in Section~\ref{sec:split-vfl-release} are special cases of this
general linear framework. The mean release corresponds to
$A_m=I_d/M\in\R^{d\times d}$, with $d_m=d$ for every $m$.
For concatenation, $p=\sum_m d_m$ and
$A_m=[\,0\ \cdots\ I_{d_m}\ \cdots\ 0\,]^\top$,
where the $m$th block is the identity matrix and every other block $j$
is a zero matrix of size $d_j\times d_m$.
The party contributions thus occupy mutually orthogonal output blocks.
\smallskip

\begin{theorem}[\textcolor{black}{Exact sensitivity of linear releases}]
\label{thm:linear-sensitivity}
For every $k\in\{1,\ldots,M\}$,
\[
\boxed{
\begin{aligned}
\Delta_{k,\mathrm{rep}}(F)
&=2\max_{|S|=k}\max_{\norm{u}_2=1}
  \sum_{m\in S}t_m\norm{A_m^\top u}_2,\\
\Delta_{k,\pm}(F)
&=\max_{|S|=k}\max_{\norm{u}_2=1}
  \sum_{m\in S}t_m\norm{A_m^\top u}_2.
\end{aligned}}
\]
\end{theorem}

\noindent Proofs are given in Appendix~\ref{app:linear-sensitivity}.
\end{linproofadd}

\paragraph{Fragment- and user-level sensitivities.}
The cases $k=1$ and $k=M$ correspond to fragment- and user-level protection,
respectively. Writing $\Delta_{\mathrm{frag}}(F)=\Delta_{1,\mathrm{rep}}(F)$ and
$\Delta_{\mathrm{usr}}(F)=\Delta_{M,\mathrm{rep}}(F)$,
Lemma~\ref{lem:sens-rep} gives
\[
\begin{aligned}
\Delta_{\mathrm{frag}}(F)
&\le 2L_{1,\mathrm{rep}}\max_m t_m,
&\qquad
\Delta_{\mathrm{usr}}(F)
&\le 2L_{M,\mathrm{rep}}
\sqrt{\sum_{m=1}^{M}t_m^2}.
\end{aligned}
\]
These bounds will be used in the calibration analysis below.

\begin{linimpact}
\paragraph{Add/remove adjacency.}
Analogous results hold for $\sim^{\pm}_{(k)}$,
with $\Delta_{k,\pm}(F)=\tau_k$ under concatenation.
Details and proofs are given in Appendix~\ref{app:pm}.
\end{linimpact}

\endgroup

\hypertarget{sec:routeA}{}
\subsection{Route A: DP on $\sim_{\mathrm{frag}}$, then extend to multiple fragments}

Let $(\varepsilon_1,\delta_1)$ be the fragment-level privacy budget, with $0<\varepsilon_1<1$ and $0<\delta_1<1$.\footnote{\textcolor{black}{The classical Gaussian calibrations in Sections~6.2--6.3 assume $0<\varepsilon<1$; the subsequent zCDP comparison and experiments do not require this restriction.}}
We first seek to establish $(\varepsilon_1,\delta_1)$-DP
under $\sim_{\mathrm{frag}}$, meaning that
\[
\begin{gathered}
\forall D\sim_{\mathrm{frag}}D',\ \forall B\in\cB(\R^p),\\
\Prb\bigl(\mathcal{M}(D)\in B\bigr)\le e^{\varepsilon_1}\,
\Prb\bigl(\mathcal{M}(D')\in B\bigr)+\delta_1 .
\end{gathered}
\]
\begin{linimpact}
\paragraph{(A1) Noise calibration on $\Delta_{\mathrm{frag}}(F)$.}

To obtain this guarantee, we use the fragment-level sensitivity
bound $2L_{1,\mathrm{rep}}\,\tau_1$, which is exact for the
concatenation and mean releases studied below. We therefore set
\[
\sigma_A:=\frac{2L_{1,\mathrm{rep}}\,\tau_1}{\varepsilon_1}\sqrt{2\ln(1.25/\delta_1)} .
\]
The resulting mechanism satisfies $(\varepsilon_1,\delta_1)$-DP
under $\sim_{\mathrm{frag}}$.
\end{linimpact}

\paragraph{(A2) Extension to $k$ fragments through group privacy.}

We now keep the mechanism unchanged and apply group privacy
to obtain a guarantee for the joint replacement of $k$ fragments.

\smallskip
\begin{lemma}[Lifting a fragment-level guarantee]
\label{lem:lift-rep}
\rmk{If $\mathcal{M}$ is $(\varepsilon_1,\delta_1)$-DP for $\sim_{\mathrm{frag}}$, then for
every $k\in\{1,\dots,M\}$ it is $(k\varepsilon_1,\tilde\delta_k)$-DP for
$\sim^{\mathrm{rep}}_{(k)}$, with
$\tilde\delta_k:=\sum_{j=0}^{k-1} e^{j\varepsilon_1}\delta_1$.}
\end{lemma}

\begin{proof}
Apply group privacy by replacing one fragment at a time.
Full derivation in Appendix~\ref{app:groupA}.
\end{proof}

\hypertarget{sec:routeB}{}
\subsection{Route B: prove DP directly for multiple fragments}

With the same clipping assumptions, Route B directly calibrates
the Gaussian mechanism to the sensitivity $\Delta_{k,\mathrm{rep}}(F)$
defined in \hyperlink{sec:sens}{Section~6.1} for the joint change of $k$ fragments
under $\sim^{\mathrm{rep}}_{(k)}$, without a group-privacy lift.

How the parties pick the thresholds $(t_m)$ is
a separate design question, treated in Appendix~\ref{app:floor}.

\noindent\begin{minipage}{\linewidth}
\paragraph{(B1) Noise calibration on $\Delta_{k,\mathrm{rep}}(F)$.}

\begin{lemma}[Direct calibration at granularity $k$]
\label{lem:calib-direct}
Let $0<\varepsilon_k<1$ and $0<\delta_k<1$.
\rmk{For every $k\in\{1,\dots,M\}$, the Gaussian mechanism calibrated on
$\Delta_{k,\mathrm{rep}}(F)$ at
\[
\sigma_B:=\frac{\Delta_{k,\mathrm{rep}}(F)}{\varepsilon_k}\sqrt{2\ln(1.25/\delta_k)}
\]
is $(\varepsilon_k,\delta_k)$-DP for $\sim^{\mathrm{rep}}_{(k)}$.}
\end{lemma}
\end{minipage}\par

\begin{proof}
$\Delta_{k,\mathrm{rep}}(F)$ is by definition the $\ell_2$ sensitivity of $F$ under
$\sim^{\mathrm{rep}}_{(k)}$, so the Gaussian mechanism calibrated on it is DP for that
adjacency \citep[Thm.~3.22]{dwork2014algorithmic}, with no step to compose.
\end{proof}

User level is the case $k=M$, with $\Delta_{M,\mathrm{rep}}=\Delta_{\mathrm{usr}}$ and
$(\varepsilon_M,\delta_M)=(\varepsilon_{\mathrm{usr}},\delta_{\mathrm{usr}})$.

\hypertarget{sec:cmp}{}
\subsection{Comparing the two routes under composition}

Having established both calibration strategies, we compare
their noise requirements under the same target zCDP budget.
Let $\rho_k$ denote this budget for
$\sim^\star_{(k)}$, $\star\in\{\mathrm{rep},\pm\}$,
and $T$ the number of releases of $F$.

\begin{proposition}[Exact calibration identity]
\label{prop:noise-ratio}
\[
\boxed{\
\frac{\sigma_A}{\sigma_B}=\frac{k\,\Delta_{1,\star}(F)}{\Delta_{k,\star}(F)}\ }
\]
whatever $T$ and $\rho_k$.
\end{proposition}

\begin{proof}
To meet the target budget $\rho_k$, Route A calibrates at fragment level with budget
$\rho_k/k^2$, accounting for group privacy. Route B calibrates directly to $\rho_k$.
Taking the ratio of the resulting noise levels cancels both $T$ and $\rho_k$.
Full derivation in Appendix~\ref{app:cmp}.
\end{proof}

\begin{samepage}
For linear releases, the exact identity yields sharp bounds that also
cover unequal per-party sensitivities.
For a linear release $F$, let $b_m:=t_m\norm{A_m}_{\mathrm{op}}$
for every $m\in\mathcal P$, where
$\norm{A_m}_{\mathrm{op}}:=\max_{\norm{v}_2=1}\norm{A_mv}_2$
is the Euclidean operator norm. Write
$b_{(1)}\geq\cdots\geq b_{(M)}$ for these values in decreasing order,
and assume $b_{(1)}>0$.
\begingroup\color{black}
\begin{theorem}[Sharp bounds for linear releases]
\label{thm:extremal-calibration-gaps}
\color{black}
For both replacement and add/remove adjacencies and every
$k\in\{1,\ldots,M\}$,
\[
\boxed{
\frac{k b_{(1)}}{\displaystyle\sum_{j=1}^{k}b_{(j)}}
\leq\frac{\sigma_A}{\sigma_B}
\leq\frac{k b_{(1)}}{\displaystyle\sqrt{\sum_{j=1}^{k}b_{(j)}^2}}.}
\]
Both bounds are tight over the class of linear releases.
\end{theorem}
\end{samepage}
\noindent Proof in Appendix~\ref{app:linear-gap-bounds}.

\noindent\textbf{Interpretation.} When $b_m=c>0$ for every
$m\in\mathcal P$, the bounds reduce to
\[
1\leq\frac{\sigma_A}{\sigma_B}\leq\sqrt{k}.
\]
When $b_{(j)}/b_{(1)}\to0$ for every $j\geq2$, both bounds
converge to $k$. Thus, strong sensitivity heterogeneity can
induce a substantial calibration gap regardless of the release geometry.
\par\endgroup

\begin{linimpact}
\subsubsection{Interpreting $\sigma_A/\sigma_B$}

Route A calibrates to $k$ times the fragment-level sensitivity,
whereas Route B uses the sensitivity of the joint change.
The resulting noise ratio depends on the release structure.
Table~\ref{tab:noise-ratio} gives the exact noise ratios for concatenation
and mean releases, where $s_k$ is the sum of the $k$ largest clipping
thresholds.

\begin{table}[ht]
\centering\small
\setlength{\tabcolsep}{3pt}
\caption{\mdseries\textbf{Canonical linear-release special cases under replacement adjacency}; at $t_m=t$ for all $m$, the mean release gives $\sigma_A=\sigma_B$.}
\label{tab:noise-ratio}
\begin{tabular}{@{}llccc@{}}
\hline
released & $F$ & $L_{S,\mathrm{rep}}$
    & $\sigma_A/\sigma_B$ & $t_m=t\ \forall m$\\
\hline
$M$ fragments & concat. & $1$
    & $k\,\tau_1/\tau_k$ & $\sqrt{k}$\\
one aggregate & mean & $\sqrt{|S|}/M$
    & $k\,\tau_1/s_k$ & $1$\\
\hline
\end{tabular}
\end{table}

\input{tables/tab_existing}

Table~\ref{tab:noise-ratio} realizes the sharp bounds of
Theorem~\ref{thm:extremal-calibration-gaps}: the mean attains the lower
bound and concatenation the upper bound for any clipping-threshold profile.
These ratios satisfy
\[
\sqrt{k}\leq\frac{k\tau_1}{\tau_k}\leq k,
\qquad
1\leq\frac{k\tau_1}{s_k}\leq k,
\]
respectively, with both lower bounds attained when the $k$ largest
thresholds are equal. Rescaling all thresholds leaves the ratios
unchanged, whereas heterogeneous thresholds can increase the cost of
Route A relative to Route B. Thus, the equality of the two routes for
homogeneous mean releases does not extend to general aggregation.

Under add/remove adjacency, the ratios at equal thresholds
remain $\sqrt{k}$ for concatenation and $1$ for the mean release.
Converting $\rho_k$ to $(\varepsilon_k,\delta_k)$ does not
affect the ratio; the user-level case corresponds to $k=M$.
Both results are detailed in Appendix~\ref{app:cmp}.
\end{linimpact}

\begin{linimpact}\begingroup
\paragraph{Optimal weighting of the aggregate.}
With unequal thresholds, the mean release has a gap that stems from its uniform weights. Consider a weighted release $F_w=\sum_m w_m h_m$ with $w_m\ge0$ and $\sum_m w_m=1$; the mean is the case $w_m=1/M$. The corresponding sensitivity ratio is the weighted-summation case used to establish tightness in the proof of Theorem~2 (Appendix~\ref{app:linear-gap-bounds}).
At user level ($k=M$), the ratio is minimized when all $u_m:=w_m t_m$ are equal, which determines the weights uniquely:
\[
\min_{w}\frac{\sigma_A}{\sigma_B}=1
\quad\text{attained only at}\quad
w_m=\frac{1/t_m}{\sum_j 1/t_j}.
\]
Each fragment is thus divided by its threshold before averaging. On the threshold profiles of Section~\ref{sec:het-thresholds}, the uniform mean reaches $\sigma_A/\sigma_B=3.08$ (Table~\ref{tab:exp-heterogeneous-clip}), while this weighting brings it to~$1$.
\endgroup
\end{linimpact}

\hypertarget{sec:exp}{}

\section{Experimental Evaluation of the Framework}

\paragraph{\textbf{Scope of the privacy guarantees and encoder training.}}
As discussed in Section~\ref{sec:cross-fragment-attack}, embedding-level DP provides a meaningful guarantee against inversion attacks but is distinct from raw-data DP.
Our analysis covers the embedding releases $h_i^{(m)} = \phi_m(x_i^{(m)})$
and their composition over $T$ training rounds, rather than end-to-end DP
with respect to the raw data. When the encoders $\phi_m$ are trained on
private data, changing one user's fragment can affect other users'
subsequent embeddings through encoder updates. Accounting for these
dependencies would require either privatizing encoder updates with DP-SGD
and composing all privacy costs, or calibrating the embedding noise to
the sensitivity of the full training transcript. We instead allocate the
entire budget to embedding releases. Under additive composition, any split
$\rho = \rho_{\mathrm{rel}} + \rho_{\mathrm{enc}}$ with
$\rho_{\mathrm{enc}} \ge 0$ requires
\[
  \sigma = \Delta\sqrt{\frac{T}{2\rho_{\mathrm{rel}}}} \;\ge\; \Delta\sqrt{\frac{T}{2\rho}},
\]
the noise level we use. Our noise is thus a lower bound within this
accounting framework, and the resulting utility an optimistic reference
for end-to-end protection. This reference matters because perturbing
intermediate representations alone can already severely degrade predictive
utility.

\subsection{Experimental setup}
\label{sec:dp-experiments}

\begin{linimpact}
We compare two release structures. Under \textsc{conc}, the $M$ fragments are released
separately and concatenated; under \textsc{mean}, a single aggregate is released. We use two
VFL protocols. \textsc{svfl} is standard VFL \citep{liu2022fedbcd}, with one predictor over
all $M$ blocks, and therefore requires every block to be present. \textsc{plug} is PlugVFL
\citep{sun2024plugvfl}, trained with party dropout to handle batches with missing blocks. Outside
Section~\ref{sec:exp-existing}, we use \textsc{svfl} in every experiment except the
{\color{black}partial-observation experiments, for which we use PlugVFL and LASER-VFL \citep{valdeira2025vertical}.}
\end{linimpact}

\begin{center}\footnotesize
\begin{tabular}{@{}lccc@{}}
\hline
Dataset & Model & Parties & Metric\\
\hline
HAPT & MLP & $M\in\{2,4,6,8,10\}$ & accuracy\\
CIFAR-10 & $4\times$ResNet-18 & $M=4$ & accuracy\\
\hline
\end{tabular}
\end{center}

The main experiments use HAPT \citep{reyesortiz2016transition} and CIFAR-10
\citep{krizhevsky2009learning}. Additional inference-attack results on UCI's Default
of Credit Card Clients (Credit) \citep{yeh2009comparisons} are reported in
Appendix~\ref{app:attack-detail}.

\paragraph{Public pretraining.}
At small privacy budgets, noisy embedding releases severely degrade accuracy when extractors
are trained without public initialization, making the predicted calibration gap difficult to observe. We
therefore initialize each extractor from public data and account only for the embedding releases during private fine-tuning, excluding the privacy cost of encoder updates.
\begingroup\color{black}\hypersetup{citecolor=black,linkcolor=black}
We use CIFAR-100 \citep{krizhevsky2009learning} for CIFAR-10 and HAR-AAL
\citep{davis2016aal} for HAPT, with the same party-specific input blocks.
The reported privacy accounting concerns the training
phase following public initialization. For HAR-AAL
and HAPT, our screening found no matching records
or windows.
Without public pretraining, substantially larger privacy budgets are required for informative
results; additional results are reported in Appendix~\ref{app:nopretrain}, and the HAPT pretraining protocol in Appendix~\ref{app:loweps-hapt}.
\endgroup

Noise is added to the training-time releases, while inference remains clean.
The learning rate is tuned on a validation split for each
$(\text{release},\text{route},\varepsilon)$ cell, using the same procedure for both routes.
Main results are averaged over ten seeds, except the
partial-observation results, which use three; figures report the standard error of the
mean. With public pretraining, zCDP accounts for one release per epoch on HAPT and CIFAR-10
($T=2$ and $20$, respectively). Further settings are reported in
Appendix~\ref{app:impl}.
Every calibration uses the zCDP conversion. Table~\ref{tab:baselines-stated} alone reports exact
$\varepsilon$, since it serves as a lower bound.

\subsection{Existing split-VFL mechanisms under release-only calibration}
\label{sec:exp-existing}

We apply our framework to existing split-VFL mechanisms. We first examine the scope of their original privacy guarantees and the corresponding user-level embedding privacy budgets under their original settings (Table~\ref{tab:baselines-stated}).

To compare these mechanisms under equivalent privacy guarantees, we calibrate their releases to a common user-level embedding privacy budget on CIFAR-10, preserving the released objects, noise placement, and server-side combination.

{\color{black}Table~\ref{tab:baselines-cifar} shows that, at the smallest budget, $\varepsilon_{\mathrm{usr}}=5.3$, every mechanism loses at least $14$ points of accuracy relative to training without noise, and OPUS-VFL stays at chance. As the privacy budget increases, utility recovery varies substantially across mechanisms, both with and without pretraining. Direct calibration (Route B) improves accuracy by up to 37.9 percentage points over calibration through group privacy (Route A), as observed for PlugVFL~\cite{sun2024plugvfl}.

These results put the absence of user-level guarantees for the training transcript in existing work into perspective. Strong privacy protection of the exchanged embeddings alone already substantially degrades the utility of the transmitted information, even before accounting for the privacy cost of encoder training. Achieving strong user-level guarantees for the full training transcript while maintaining satisfactory utility therefore appears particularly challenging for existing split-VFL mechanisms.}

\begin{figure*}[!t]
\centering
\begin{minipage}[b]{0.325\textwidth}
\centering
\includegraphics[width=\linewidth,height=0.95\linewidth,trim=0 0 345.6bp 0,clip]{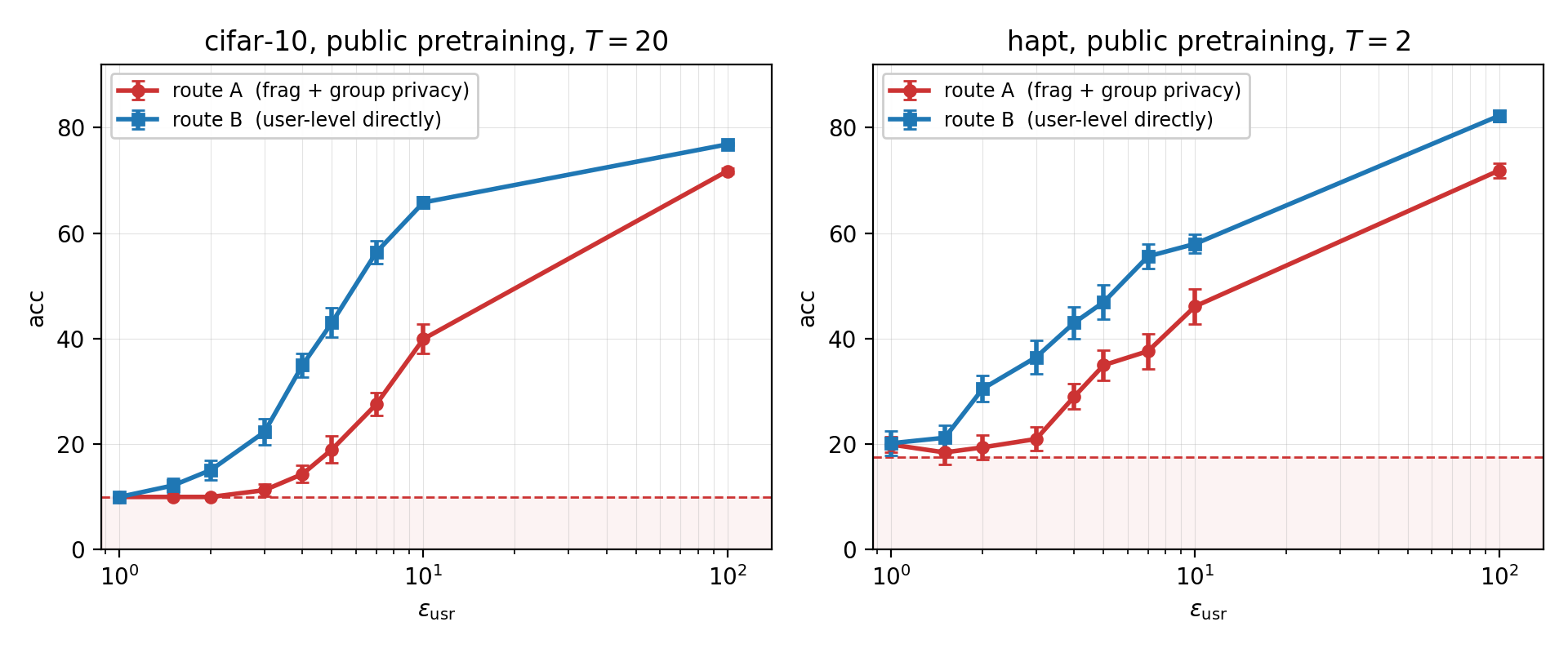}
\par\smallskip
{\footnotesize (a) CIFAR-10: calibration routes.}
\end{minipage}\hfill
\begin{minipage}[b]{0.325\textwidth}
\centering
\includegraphics[width=\linewidth,height=0.95\linewidth,trim=0 0 0 0,clip]{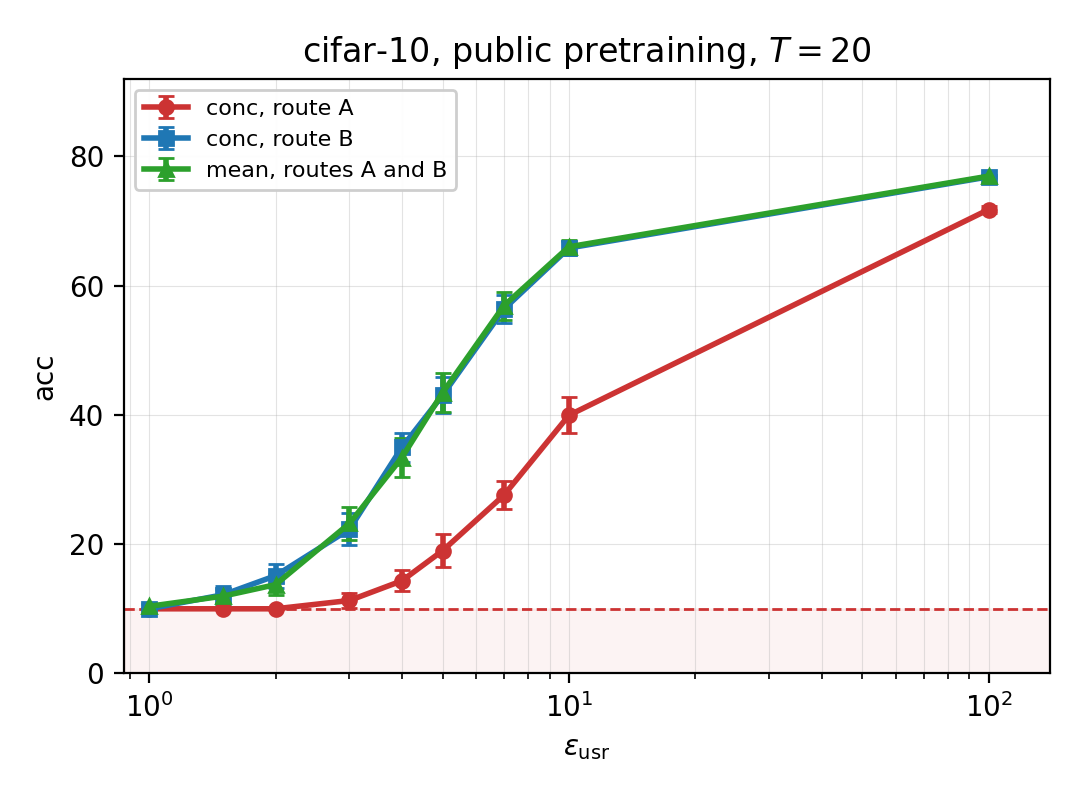}
\par\smallskip
{\footnotesize (b) CIFAR-10: release structures.}
\end{minipage}\hfill
\begin{minipage}[b]{0.325\textwidth}
\centering
\includegraphics[width=\linewidth,height=0.95\linewidth,trim=345.6bp 0 0 0,clip]{figures/route_gap_pretrained_both.png}
\par\smallskip
{\footnotesize (c) HAPT: calibration routes.}
\end{minipage}
\caption{\mdseries\textbf{$M=4$, $k=4$, equal thresholds, public pretraining.} (a,b) CIFAR-10, $T=20$,
pretrained on CIFAR-100. (c) HAPT, $T=2$, pretrained on HAR-AAL. Panels (a,c) compare
calibration routes under separate releases; panel (b) compares release structures on
CIFAR-10. Separate releases retain the calibration gap; the mean release matches Route B
on both datasets (Table~\ref{tab:release-structure}). Bars: standard error over ten seeds.}
\label{fig:exp-calibration-gap}
\end{figure*}

\subsection{Determinants of the calibration cost}
\label{sec:exp-cost}

{\color{black}We investigate the factors that govern the calibration cost and its impact on model utility: protected granularity, release structure, sensitivity heterogeneity, and partial observation.}

\begin{table}[!ht]
\centering\footnotesize\setlength{\tabcolsep}{3pt}
\caption{\mdseries\textbf{Accuracy (\%) of Routes A and B}, $M=4$, separate releases, pretrained extractors. At $k=1$ the
routes coincide; as $k$ grows, Route A pays $\sqrt{k}$ times more noise and loses accuracy.}
\label{tab:exp-scaling-k}
\setlength{\tabcolsep}{2pt}
\resizebox{0.80\columnwidth}{!}{\begin{tabular}{@{}cclrrrr@{\hskip 12pt}rrrr@{}}\toprule
 & & & \multicolumn{4}{c}{\textit{CIFAR-10, $T=20$}} & \multicolumn{4}{c}{\textit{HAPT, $T=2$}}\\
\cmidrule(lr){4-7}\cmidrule(lr){8-11}
 & & & \multicolumn{4}{c}{accuracy at $\varepsilon_k=$} & \multicolumn{4}{c}{accuracy at $\varepsilon_k=$}\\
$k$ & $\sigma_A/\sigma_B$ & Route & $10$ & $5$ & $3$ & $1$ & $10$ & $5$ & $3$ & $1$\\\midrule
1 & 1.00 & A=B & 71.8 & 67.3 & 52.4 & 15.8 & 56.7 & 58.0 & 54.1 & 31.2\\
2 & 1.41 & A & 65.8 & 43.0 & 24.4 & 10.0 & 58.0 & 46.0 & 36.5 & 20.2\\
 & & B & 70.7 & 58.1 & 38.0 & 11.2 & 57.3 & 56.4 & 44.4 & 20.2\\
3 & 1.73 & A & 52.2 & 26.8 & 14.6 & 10.0 & 54.0 & 37.5 & 29.7 & 20.0\\
 & & B & 68.4 & 49.0 & 29.4 & 10.3 & 57.8 & 52.2 & 38.6 & 19.3\\
4 & 2.00 & A & 39.9 & 19.0 & 11.3 & 10.0 & 46.1 & 35.0 & 21.0 & 19.9\\
 & & B & 65.8 & 43.0 & 22.3 & 10.0 & 58.0 & 46.9 & 36.5 & 20.2\\
\bottomrule\end{tabular}}
\end{table}

\subsubsection{Cost of multi-fragment protection}
\label{sec:cost-multifragment}

Keeping $M=4$, we vary the protected scope by letting $k$, the number of fragments that may
change jointly, range from $1$ to $4$ (Table~\ref{tab:exp-scaling-k}). At $k=1$, both routes
use the same calibration and, at matched seeds, the same mechanism, so the measured gap is
exactly zero and serves as a control on the comparison. As $k$ increases, the measured
quotient $\sigma_A/\sigma_B$ follows the predicted $\sqrt{k}$, and the utility gap generally
widens where the accuracy curve is sensitive to noise.

At the same target budget, lifting a one-fragment guarantee adds more noise than
calibrating directly for the joint change and can substantially reduce utility. In
Figure~\ref{fig:exp-calibration-gap}(a,c), the difference reaches $28.8$ accuracy points on
CIFAR-10 at $\varepsilon_{\mathrm{usr}}=7$ and $18.0$ on HAPT at the same budget. The matched-noise control and full budget
sweep are reported in Appendices~\ref{app:dptables} and~\ref{app:nopretrain}. Scaling with the number of parties is examined in Appendix~\ref{app:parties}.

\begin{table}[H]
\centering\footnotesize\setlength{\tabcolsep}{4pt}
\caption{\mdseries\textbf{Per-party (\textsc{conc}) versus aggregate (\textsc{mean}) releases}, $M=4$, $k=4$,
equal thresholds, public pretraining. Accuracy (\%).}
\label{tab:release-structure}
\begin{tabular}{@{}r@{\hskip 8pt}ccc@{\hskip 10pt}ccc@{}}
\hline
& \multicolumn{3}{c}{CIFAR-10, $T=20$} & \multicolumn{3}{c}{HAPT, $T=2$}\\
\cmidrule(lr){2-4}\cmidrule(lr){5-7}
$\varepsilon_{\mathrm{usr}}$ & \multicolumn{2}{c}{\textsc{conc}} & \textsc{mean} & \multicolumn{2}{c}{\textsc{conc}} & \textsc{mean}\\
 & A & B & & A & B & \\
\hline
10 & 39.9 & 65.8 & 66.0 & 46.1 & 58.0 & 57.0\\
 5 & 19.0 & 43.0 & 43.4 & 35.0 & 46.9 & 49.1\\
 3 & 11.3 & 22.3 & 23.2 & 21.0 & 36.5 & 35.0\\
 1 & 10.0 & 10.0 & 10.4 & 19.9 & 20.2 & 21.4\\
\hline
\end{tabular}
\end{table}

\subsubsection{Impact of release structure}

The release structure changes the overhead. For the mean mechanism analyzed here, with
equal clipping thresholds and $k=M$, both routes use the same calibration. The two curves
therefore overlap under the aggregate release, whereas separate releases retain the gap
(Figure~\ref{fig:exp-calibration-gap}(b), Table~\ref{tab:release-structure}). The coincidence is exact rather than approximate:
the $k$-fragment sensitivity is $k$ times the one-fragment sensitivity here, so the two routes
are the same mechanism.

\begin{figure}[ht]
\centering
\includegraphics[width=0.38\textwidth,trim=362bp 0 0 0,clip]{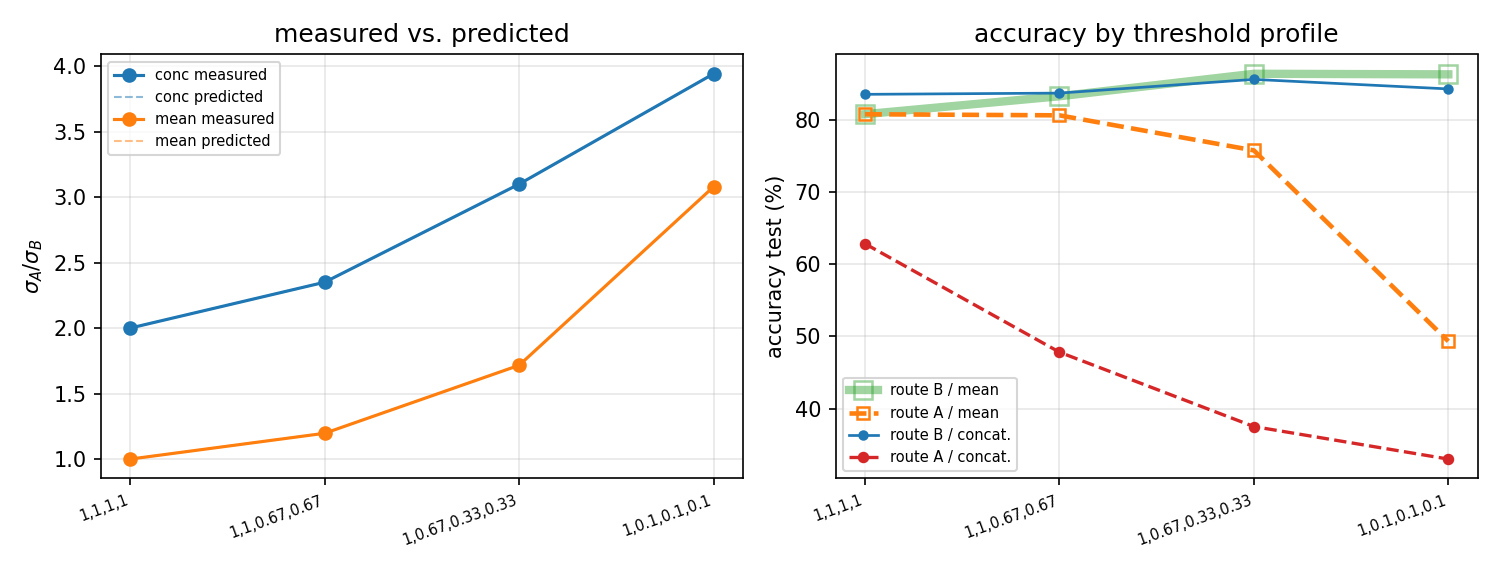}
\begingroup\color{black}
\caption{\mdseries\textbf{How unequal clipping thresholds change HAPT accuracy.} The
horizontal axis lists the normalized per-party threshold profiles.}
\label{fig:exp-heterogeneous-clip}
\endgroup
\end{figure}

\subsubsection{Heterogeneous clipping thresholds}
\label{sec:het-thresholds}

We also examine how unequal clipping thresholds affect the noise gap and model utility. Different
clipping thresholds lead to different per-party sensitivities. Equal thresholds minimize
$\sigma_A/\sigma_B$ (Appendix~\ref{app:floor}), and the results in
Table~\ref{tab:exp-heterogeneous-clip} confirm that the gap widens as thresholds become more
unequal. The ratio increases from $2.00$ to $3.94$ for separate releases and from $1.00$ to
$3.08$ for mean aggregation, closely matching the theoretical predictions.
Figure~\ref{fig:exp-heterogeneous-clip} and the last two columns of Table~\ref{tab:exp-heterogeneous-clip} show that
Route A also tends to lose accuracy, while Route B remains relatively stable, although the
variance is high for Route A. This comparison shows that the two routes coincide under mean
aggregation with equal thresholds, while direct calibration requires at most as much noise as
the alternative, regardless of the clipping threshold profile.

\begin{table}[t]
\centering\footnotesize\setlength{\tabcolsep}{3pt}
\caption{\mdseries\textbf{Noise gaps and utility of both calibration routes under increasingly unequal clipping thresholds.}}
\label{tab:exp-heterogeneous-clip}\label{tab:exp-heterogeneous-clip-acc}
\resizebox{\columnwidth}{!}{\begin{tabular}{@{}llrrrrr@{}}
\hline
profile & release & $\sigma_A$ & $\sigma_B$ & $\sigma_A/\sigma_B$ & acc A (\%) & acc B (\%)\\
\hline
$1,1,1,1$ & conc. & 5.581 & 2.791 & 2.000 & $62.86\pm16.29$ & $83.56\pm5.37$\\
$1,1,1,1$ & mean & 1.395 & 1.395 & 1.000 & $80.80\pm5.96$ & $80.81\pm5.96$\\
$1,1,0.67,0.67$ & conc. & 5.581 & 2.375 & 2.350 & $47.83\pm2.76$ & $83.73\pm6.87$\\
$1,1,0.67,0.67$ & mean & 1.395 & 1.165 & 1.197 & $80.65\pm7.90$ & $83.29\pm6.46$\\
$1,0.67,0.33,0.33$ & conc. & 5.581 & 1.801 & 3.099 & $37.52\pm17.79$ & $85.63\pm4.71$\\
$1,0.67,0.33,0.33$ & mean & 1.395 & 0.813 & 1.716 & $75.79\pm10.07$ & $86.41\pm3.20$\\
$1,0.1,0.1,0.1$ & conc. & 5.581 & 1.416 & 3.941 & $33.01\pm16.33$ & $84.31\pm3.39$\\
$1,0.1,0.1,0.1$ & mean & 1.395 & 0.453 & 3.079 & $49.34\pm10.16$ & $86.33\pm1.12$\\
\hline
\end{tabular}}
\end{table}

\begin{table}[H]
\begingroup\color{black}
\centering\footnotesize
\setlength{\tabcolsep}{7pt}
\renewcommand{\arraystretch}{1.12}
\caption{\mdseries\textbf{Accuracy (\%) under partial observation} ($M=4$): calibration at $\Delta_M$ versus $\Delta_k$. PlugVFL: CIFAR-10, $T=20$, CIFAR-100 pretraining. LASER-VFL: HAPT, $T=2$, Route B, separate release, three seeds; details in Table~\ref{tab:laser-missfrag}.}
\label{tab:exp-missing-fragments}
\begin{tabular}{@{}r@{\hskip 12pt}cc@{\hskip 12pt}cc@{\hskip 12pt}c@{}}
\toprule
& \multicolumn{2}{c}{$k=2$} & \multicolumn{2}{c}{$k=3$} & $k=4$\\
\cmidrule(lr){2-3}\cmidrule(lr){4-5}\cmidrule(l){6-6}
$\varepsilon_{\mathrm{usr}}$ & $\Delta_M$ & $\Delta_k$ & $\Delta_M$ & $\Delta_k$ & $\Delta_M=\Delta_k$\\
\midrule
\multicolumn{6}{@{}l}{\textit{PlugVFL / CIFAR-10}}\\
10 & 70.2 & 74.6 & 78.1 & 78.9 & 79.7\\
 5 & 49.2 & 64.6 & 65.2 & 70.2 & 70.9\\
 3 & 23.5 & 41.3 & 40.5 & 47.9 & 50.6\\
\multicolumn{6}{@{}l}{\textit{LASER-VFL / HAPT}}\\
30 & 38.8 & 39.9 & 43.5 & 46.1 & 45.5\\
10 & 32.1 & 33.0 & 35.3 & 38.1 & 35.2\\
 5 & 29.8 & 31.3 & 32.4 & 33.1 & 26.7\\
 3 & 27.7 & 29.5 & 23.5 & 26.9 & 19.6\\
\bottomrule
\end{tabular}
\endgroup
\end{table}

\subsubsection{Partially Observed Users}

Finally, we consider the case of a user observed by only $k<M$ parties. We compare a calibration based on the full-user sensitivity $\Delta_M$ against a direct calibration accounting for the number of present fragments, $\Delta_k$. For these experiments, the noise scale is fixed for each configuration, and fragment presence is assumed to be public.

We apply our calibration to two VFL protocols originally without DP protection: PlugVFL, which employs party dropout during training to handle missing fragments, and LASER-VFL, which is natively designed to operate across different subsets of parties. In LASER-VFL, the server requires individual access to the embeddings to construct the inputs for its various prediction heads. This protocol thus illustrates a setting where mean aggregation prior to transmission (which closes the gap between routes A and B under homogeneous sensitivities) is not an option.

Table~\ref{tab:exp-missing-fragments} shows that calibrating to $\Delta_k$ improves utility across all partially observed configurations studied. On PlugVFL, gains increase as the privacy budget decreases and the number of missing fragments grows, reaching up to 17.8 points in accuracy. More modest, yet consistent, gains are also observed on LASER-VFL, reaching up to 3.4 points. These results highlight the benefit of adapting the calibration to the number of present fragments when this information is available at release time. While this adaptation reduces the noise overhead, it cannot compensate for the information loss due to missing fragments.

\begin{table}[H]
\centering\footnotesize\setlength{\tabcolsep}{3pt}
\caption{\mdseries\textbf{Cross-party inference under progressively stronger protection of side fragments} ($M=4$): target $R^2$, target-only\,/\,target+side.}
\label{tab:cross-party-granularity}
\resizebox{0.86\columnwidth}{!}{\begin{tabular}{@{}lcccc@{}}\toprule
Configuration & $\rho_{\mathrm{usr}}/\rho_0$ & $\varepsilon_{\mathrm{usr}}$ & Breast Cancer & Credit Card\\
\midrule
\multicolumn{5}{@{}l}{$\varepsilon_0=16$}\\
Fragment-level & $4.00$ & $38.9$ & $0.32\,/\,0.44$ & $0.02\,/\,0.10$\\
1 reinforced & $3.25$ & $33.8$ & $0.07\,/\,0.31$ & $-0.05\,/\,0.04$\\
2 reinforced & $2.50$ & $28.5$ & $0.07\,/\,0.26$ & $-0.05\,/\,0.01$\\
3 reinforced & $1.75$ & $22.6$ & $0.07\,/\,0.24$ & $-0.05\,/\,-0.01$\\
User-level (Route B) & $1.00$ & $16.0$ & $0.07\,/\,0.17$ & $-0.05\,/\,-0.03$\\
\midrule
\multicolumn{5}{@{}l}{$\varepsilon_0=64$}\\
Fragment-level & $4.00$ & $184$ & $0.57\,/\,0.63$ & $0.38\,/\,0.52$\\
1 reinforced & $3.25$ & $156$ & $0.45\,/\,0.58$ & $0.12\,/\,0.37$\\
2 reinforced & $2.50$ & $127$ & $0.45\,/\,0.57$ & $0.12\,/\,0.33$\\
3 reinforced & $1.75$ & $97$ & $0.45\,/\,0.55$ & $0.12\,/\,0.28$\\
User-level (Route B) & $1.00$ & $64$ & $0.45\,/\,0.52$ & $0.12\,/\,0.24$\\
\bottomrule\end{tabular}}
\par\smallskip\raggedright\footnotesize $\rho_0$: fragment-level zCDP budget for $(\varepsilon_0,\delta=10^{-5})$. Means over 3 seeds and reinforced-side choices. See Appendix~\ref{app:attack}.
\end{table}

\subsection{Impact of Protection Granularity on Cross-Party Inference}

Section~4 demonstrated that inter-fragment dependencies enable the reconstruction of a fragment despite the perturbation of its embedding. We now investigate whether strengthening the protection of the target alone is sufficient to mitigate this risk.

Starting from a fragment-level calibration (Table~\ref{tab:cross-party-granularity}), we double the noise standard deviation on the target, and then successively on the remaining fragments, until reaching user-level calibration. Although the privacy budgets $\varepsilon$ considered are large, embedding inversion attacks without an external generative prior are particularly sensitive to noise. These experiments thus allow us to evaluate the information reconstructible from the representations leaked by the protocol, as well as the effect of their perturbation.

On the Breast Cancer dataset ($\varepsilon_0 = 16$), strengthening the target reduces the target-only $R^2$ from 0.32 to 0.07, whereas exploiting the remaining fragments still achieves an $R^2$ of 0.31. Progressively strengthening these other fragments brings this score down to 0.17 while keeping the target's protection constant. The Credit Card dataset exhibits a similar trend at $\varepsilon_0 = 64$ (decreasing from 0.37 to 0.24). However, the impact of joint protection on reconstruction varies depending on the dataset and the privacy budget considered.

\section{Discussion}

Most work on DP in VFL establishes guarantees for a given protocol. A complementary approach is to start from the desired guarantees and identify the conditions needed to achieve them across different VFL architectures. This first requires a way to compare guarantees across protocols. However, two protocols reporting the same privacy budget do not necessarily provide the same protection if they differ in their protected objects or adjacency relations. Our framework provides a common basis for making these differences explicit.

Once the guarantee is fixed, its cost depends on how the protocol combines the parties' contributions. Our analysis of linear releases shows, in particular, that the benefit of direct calibration at the target granularity depends as much on the geometry of the release as on the heterogeneity of sensitivities, even when contributions are aggregated. The choice of transformations, aggregation weights, and clipping thresholds can therefore be driven by privacy requirements alongside learning objectives.

\paragraph{Limitations.}
We focus on Gaussian mechanisms with clipping, and our exact sensitivity results are restricted to linear releases. Our inference experiments assume an adversary with auxiliary data and access to the encoders. Extending the framework to other mechanisms, architectures, and threat models is left for future work.

\section{Conclusion}

In split VFL, protecting each party's contribution in isolation does not necessarily protect the full user. Through our cross-party reconstruction attack, we showed that statistical dependencies between fragments survive local encoding and can be exploited to recover private features, particularly when protection levels vary across parties.

To capture this risk formally, we introduced a family of replacement and add/remove adjacency relations covering arbitrary subsets of a user's fragments, including partially observed users. Under these relations, we derived exact multi-fragment sensitivities for linear releases and tight bounds on the calibration gap between group-privacy lifting and direct calibration. These bounds show that extending a fragment-level guarantee to $k$ fragments can require anywhere from no extra noise to nearly $k$ times as much noise as calibrating directly, or nearly $M$ times when protecting a complete user across $M$ parties.

Experiments on tabular and image datasets confirm these predictions, while auditing nine split-VFL mechanisms under matched user-level budgets reveals substantial differences in privacy coverage and utility. Together, these findings clarify what DP guarantees in split VFL actually protect and what user-level protection costs.
\clearpage
\bibliographystyle{ACM-Reference-Format}
\bibliography{refs}

\section*{Appendix}
This appendix is organized by kind of material: Appendix~A gives the proofs and derivations behind Section~6; Appendix~B gives experimental and implementation detail for Sections~4 and~7; Appendix~C gives the audit table behind Section~2.

\app{Proofs and derivations}{app:proofs}

\subsection{Input bounds under clipping}
\label{app:clip}
\usedin{sec:clip}{Sensitivity bounds for multi-fragment changes}

\begin{linimpact}
\paragraph{Replacement.}
Fix $S$ and let $D\sim^{\mathrm{rep}}_{S}D'$ with witness $i^\star$.
For every $m\in S$, clipping and the triangle inequality give
$\norm{h_{i^\star}^{(m)}-h_{i^\star}'^{(m)}}_2\le 2t_m$, hence
\begin{gather*}
\norm{D-D'}_{S,\mathrm{rep}}^2
=\sum_{m\in S}\norm{h_{i^\star}^{(m)}-h_{i^\star}'^{(m)}}_2^2
\le 4\sum_{m\in S}t_m^2 ,\\
\norm{D-D'}_{S,\mathrm{rep}}\le 2\sqrt{\sum_{m\in S}t_m^2} .
\end{gather*}
This input bound is attained for $h_{i^\star}'^{(m)}=-h_{i^\star}^{(m)}$ with
$\norm{h_{i^\star}^{(m)}}_2=t_m$ for $m\in S$.

\end{linimpact}

\paragraph{Add/remove.}
The union is finite, so the supremum over it is the maximum of the
suprema:
\[
\begin{aligned}
\Delta_{k,\pm}(F)
&=\max_{|S|=k}\ \sup_{D\sim^{\pm}_{S}D'}\norm{F(D)-F(D')}_2\\
&=\max_{|S|=k}\Delta_{S,\pm}(F).
\end{aligned}
\]

An absent fragment is replaced by a fixed point $c$ inside the clipping ball, so that
the sensitivity bound above still applies; a padding value outside the ball would
inflate that bound. Among points in the ball, $c=0$ is the cheapest:
$\sup_{\norm{h}_2\le t_m}\norm{h-c}_2$ is $t_m$ at $c=0$ and $2t_m$ on the
boundary.

\begin{linimpact}
\subsection{Sensitivity under $k$-party replacement}
\label{app:sens-rep}
\usedin{sec:sens}{Sensitivity bounds for multi-fragment changes}

Proof of Lemma~\ref{lem:sens-rep}. A supremum over a finite union is a maximum of
suprema:
\[
\Delta_{k,\mathrm{rep}}(F)=\max_{\substack{S\subseteq\mathcal{P}\\|S|=k}}\Delta_{S,\mathrm{rep}}(F).
\]
Clipping bounds the input perturbation by
$\norm{D-D'}_{S,\mathrm{rep}}\le 2\sqrt{\sum_{m\in S}t_m^2}$, attained at
$h_{i^\star}'^{(m)}=-h_{i^\star}^{(m)}$ with $\norm{h_{i^\star}^{(m)}}_2=t_m$
(Appendix~\ref{app:clip}). Since $F$ is $L_{S,\mathrm{rep}}$-Lipschitz,
$\Delta_{S,\mathrm{rep}}(F)\le 2L_{S,\mathrm{rep}}\sqrt{\sum_{m\in S}t_m^2}$, and therefore
\[
\Delta_{k,\mathrm{rep}}(F)\le
2\max_{\substack{S\subseteq\mathcal{P}\\|S|=k}}
\Bigl(L_{S,\mathrm{rep}}\sqrt{\textstyle\sum_{m\in S}t_m^2}\Bigr) ,
\]
the tightest bound available from the subset-dependent constants. Bounding the two
factors separately,
\[
\max_{\substack{S\subseteq\mathcal{P}\\|S|=k}}
\Bigl(L_{S,\mathrm{rep}}\sqrt{\textstyle\sum_{m\in S}t_m^2}\Bigr)
\ \le\ L_{k,\mathrm{rep}}\,\tau_k ,
\]
which is the bound of Lemma~\ref{lem:sens-rep}.

The two agree when one subset attains both maxima, in particular at $t_m=t$, the second
factor then being $\sqrt{k}\,t$ for every $S$. This is the form used in the body.
\end{linimpact}

\begin{linproofadd}
\color{black}
\subsection{\textcolor{black}{Exact sensitivity of linear releases}}
\label{app:linear-sensitivity}
\paragraph{Proof of the exact-sensitivity theorem.}
For $D\sim_S^\star D'$, by linearity and adjacency,
\[
\begin{aligned}
F(D)-F(D')
&=\sum_{m=1}^{M}A_m(h_{i^\star,m}-h'_{i^\star,m})\\
&=\sum_{m\in S}A_m(h_{i^\star,m}-h'_{i^\star,m})
 =\sum_{m\in S}A_mv_m.
\end{aligned}
\]
Under replacement adjacency,
\[
\begin{aligned}
\norm{v_m}_2
&=\norm{h_{i^\star,m}-h'_{i^\star,m}}_2
 \leq\norm{h_{i^\star,m}}_2+\norm{h'_{i^\star,m}}_2\\
&\leq2t_m.
\end{aligned}
\]
Conversely, every nonzero $v_m$ satisfying this bound is realized by
$h_{i^\star,m}=v_m/2$, $h'_{i^\star,m}=-v_m/2$, and
$\norm{v_m}_2/2\leq t_m$.
Under add/remove adjacency, by zero-padding and symmetry, it suffices to
consider removal: $v_m=h_{i^\star,m}-0=h_{i^\star,m}$ and
$\norm{v_m}_2\leq t_m$, where every such $v_m$ is admissible. Set
$b_m=2t_m$ for $\star=\mathrm{rep}$ and $b_m=t_m$ for $\star=\pm$.
By density (for exact replacement), continuity and compactness,
\[
\begin{aligned}
\Delta_{S,\star}(F)
&=\sup_{D\sim_S^\star D'}\norm{F(D)-F(D')}_2\\[4pt]
&=\max_{\substack{\norm{v_m}_2\leq b_m\\m\in S}}
  \left\|\sum_{m\in S}A_mv_m\right\|_2\\[4pt]
&\overset{(a)}{=}
  \max_{\substack{\norm{v_m}_2\leq b_m\\m\in S}}
  \max_{\norm{u}_2=1}
  u^\top\sum_{m\in S}A_mv_m\\[4pt]
&=
  \max_{\substack{\norm{v_m}_2\leq b_m\\m\in S}}
  \max_{\norm{u}_2=1}
  \sum_{m\in S}(A_m^\top u)^\top v_m\\[4pt]
&=
  \max_{\norm{u}_2=1}
  \max_{\substack{\norm{v_m}_2\leq b_m\\m\in S}}
  \sum_{m\in S}(A_m^\top u)^\top v_m\\[4pt]
&\overset{(b)}{=}
  \max_{\norm{u}_2=1}\sum_{m\in S}
  \max_{\norm{v_m}_2\leq b_m}(A_m^\top u)^\top v_m\\[4pt]
&\overset{(c)}{=}
  \max_{\norm{u}_2=1}\sum_{m\in S}b_m\norm{A_m^\top u}_2,
\end{aligned}
\]
where (a) follows from Euclidean norm duality, (b) from separability over
the product domain (equivalently, additivity of support functions
\citep[Sec.~2]{chirikjian2021minkowski}), and (c) from the
Cauchy--Schwarz inequality:
\[
\begin{aligned}
(A_m^\top u)^\top v_m
&\leq\norm{A_m^\top u}_2\norm{v_m}_2\\
&\leq b_m\norm{A_m^\top u}_2.
\end{aligned}
\]
For $A_m^\top u\ne0$, equality follows by choosing
\[
v_m=b_m\frac{A_m^\top u}{\norm{A_m^\top u}_2},
\]
since
\[
\begin{aligned}
(A_m^\top u)^\top v_m
&=b_m\frac{(A_m^\top u)^\top(A_m^\top u)}
          {\norm{A_m^\top u}_2}\\
&=b_m\frac{\norm{A_m^\top u}_2^2}{\norm{A_m^\top u}_2}\\
&=b_m\norm{A_m^\top u}_2.
\end{aligned}
\]
If $A_m^\top u=0$, equality holds for any admissible $v_m$.

Finally, since $\sim_{(k)}^\star=\bigcup_{|S|=k}\sim_S^\star$,
\[
\begin{aligned}
\Delta_{k,\star}(F)
&=\sup_{D\sim_{(k)}^\star D'}\norm{F(D)-F(D')}_2\\
&=\max_{|S|=k}\sup_{D\sim_S^\star D'}\norm{F(D)-F(D')}_2\\
&=\max_{|S|=k}\Delta_{S,\star}(F)\\
&=\max_{|S|=k}\max_{\norm{u}_2=1}
  \sum_{m\in S}b_m\norm{A_m^\top u}_2.
\end{aligned}
\]
Substituting $b_m$ yields the claimed sensitivities.\hfill$\square$

\end{linproofadd}

\subsection{Add/remove: the twin statements}
\label{app:pm}
\usedin{sec:sens}{Sensitivity bounds for multi-fragment changes}

Write ${\sim^{\pm}_{(k)}}:=\bigcup_{|S|=k}{\sim^{\pm}_{S}}$ and
\begin{gather*}
\Delta_{S,\pm}(F):=\sup_{D\sim^{\pm}_{S}D'}\norm{F(D)-F(D')}_2 ,\\
\Delta_{k,\pm}(F):=\sup_{D\sim^{\pm}_{(k)}D'}\norm{F(D)-F(D')}_2 .
\end{gather*}

\begin{linadd}
\color{black}
Here $D$ and $D'$ do not have the same
present fragments, while $F$ returns a vector of $\R^p$ on both, so $F$ needs a value for
an absent one. We take a zero block under concatenation, and a denominator
held at $M$ under the mean,
$\frac1M\sum_{m\ \mathrm{present}}h_{i^\star}^{(m)}$. We refer to this convention as (H3).

\begin{lemma}[Sensitivity under $k$-party add/remove]
\label{lem:sens-pm}
Under Assumption 2 and (H3), for every $k\in\{1,\dots,M\}$, both values are attained:
\[
\begin{aligned}
\Delta_{k,\pm}(F)&=\tau_k &&\text{(concatenation)},\\
\Delta_{k,\pm}(F)&=\max_{|S|=k}\tfrac1M\textstyle\sum_{m\in S}t_m &&\text{(mean)}.
\end{aligned}
\]
\end{lemma}

\begin{proof}
As for the replacement family,
\[
\Delta_{k,\pm}(F)=\max_{|S|=k}\Delta_{S,\pm}(F),
\]
and the two values follow by specializing Theorem~\ref{thm:linear-sensitivity}
to concatenation and the mean.
\end{proof}
\end{linadd}

\paragraph{The two ends of the family.}
$\Delta^{\pm}_{\mathrm{frag}}(F)=\Delta_{1,\pm}(F)$ and
$\Delta^{\pm}_{\mathrm{usr}}(F)=\Delta_{M,\pm}(F)$, at $\tau_1=\max_m t_m$ and
$\tau_M^2=\sum_{m=1}^{M}t_m^2$.

\paragraph{Route A.}
Route A carries over to $\sim^{\pm}$, with the noise calibrated on
$\Delta_{1,\pm}(F)$.

\noindent\begin{minipage}{\linewidth}
\begin{corollary}[Lifting under add/remove]
\label{cor:lift-pm}
\rmk{If $\mathcal{M}$ is $(\varepsilon_1,\delta_1)$-DP for $\sim^{\pm}_{\mathrm{frag}}$, then
for every $k\in\{1,\dots,M\}$ it is $(k\varepsilon_1,\tilde\delta_k)$-DP for
$\sim^{\pm}_{(k)}$.}
\end{corollary}

\begin{proof}
Same chain as Lemma~\ref{lem:lift-rep}, removing one fragment at a time instead of
replacing one. Full derivation in Appendix~\ref{app:groupB}.
\end{proof}
\end{minipage}

\paragraph{Route B.}
\begin{corollary}[Direct calibration at granularity $k$, add/remove]
\label{cor:calib-direct-pm}
Let $0<\varepsilon_k<1$ and $0<\delta_k<1$.
For every $k\in\{1,\dots,M\}$, the Gaussian mechanism calibrated on $\Delta_{k,\pm}(F)$ at
\[
\sigma_B:=\frac{\Delta_{k,\pm}(F)}{\varepsilon_k}\sqrt{2\ln(1.25/\delta_k)}
\]
is $(\varepsilon_k,\delta_k)$-DP for $\sim^{\pm}_{(k)}$.
\end{corollary}

\begin{proof}
Same argument as Lemma~\ref{lem:calib-direct}, with $\Delta_{k,\pm}(F)$ as the
sensitivity under $\sim^{\pm}_{(k)}$ and Lemma~\ref{lem:sens-pm} in place of
Lemma~\ref{lem:sens-rep}.
\end{proof}

User level is the case $k=M$, with $\Delta_{M,\pm}=\Delta^{\pm}_{\mathrm{usr}}$. As for the replacement family, a
joint budget $\sum_m t_m^2\le T^2$ bounds $\Delta_{k,\pm}(F)$ by $T$ for every $k$.

\subsection{Group privacy for $\sim^{\mathrm{rep}}_{(k)}$ (replacement)}
\label{app:groupA}
\usedin{sec:routeA}{Route A}

\paragraph{The chain of neighbours.}
We define intermediate datasets $(D_k)_{k=0}^M$ by
\[
D_0 := D,
\]
and for each $k\in\{1,\dots,M\}$,
\[
h_i^{(m)}(D_k) :=
\begin{cases}
h_i^{(m)}(D) & \text{if } i\neq i^\star,\\[2mm]
h_{i^\star}'^{(m)} & \text{if } i=i^\star \text{ and } m\le k,\\[2mm]
h_{i^\star}^{(m)} & \text{if } i=i^\star \text{ and } m> k.
\end{cases}
\]
Each $D_k$ differs from $D_0$ in exactly $k$ fragments of user $i^\star$, so
$D_0\sim^{\mathrm{rep}}_{(k)}D_k$, and
\begin{gather*}
D_M = D',\\
\forall k\in\{0,\dots,M-1\},\quad
D_k \sim_{\mathrm{frag}} D_{k+1},
\end{gather*}
step $k+1$ changing party $k+1$ only.
\\
\paragraph{Composing the steps.}
Since $\mathcal{M}$ is $(\varepsilon_1,\delta_1)$-DP on $\sim_{\mathrm{frag}}$,
\[
\Prb(\mathcal{M}(D_k)\in S)\le e^{\varepsilon_1} \Prb(\mathcal{M}(D_{k+1})\in S)+\delta_1
\]
for $k=0,\dots,M-1$.
Repeating :
\[
\Prb(\mathcal{M}(D_0)\in S)
\le e^{\varepsilon_1} \Prb(\mathcal{M}(D_1)\in S)+\delta_1,
\]
\[
\begin{aligned}
&\le e^{\varepsilon_1}\Bigl(e^{\varepsilon_1} \Prb(\mathcal{M}(D_2)\in S)+\delta_1\Bigr)+\delta_1\\
&= e^{2\varepsilon_1}\Prb(\mathcal{M}(D_2)\in S) + (1+e^{\varepsilon_1})\delta_1,
\end{aligned}
\]
\[
\le e^{3\varepsilon_1}\Prb(\mathcal{M}(D_3)\in S) + (1+e^{\varepsilon_1}+e^{2\varepsilon_1})\delta_1,
\]
so that, for any $k\in\{1,\dots,M\}$,
\[
\Prb(\mathcal{M}(D_0)\in S)
\le e^{k\varepsilon_1}\Prb(\mathcal{M}(D_k)\in S)+\Bigl(\sum_{j=0}^{k-1} e^{j\varepsilon_1}\Bigr)\delta_1.
\]

\subsection{Group privacy for $\sim^{\pm}_{(k)}$ (add/remove)}
\label{app:groupB}
\usedin{sec:routeA}{Route A}

\pOneAdd{We define intermediate datasets $(D_k)_{k=0}^{M}$ by $D_0:=D$. For each
$k\in\{1,\dots,M\}$, $D_k$ has presence set
\[
I\setminus\bigl(\{i^\star\}\times\{1,\dots,k\}\bigr)
\]
and has the same embedding values as $D$ for every pair that remains present.}
\pOneAdd{Then
\begin{gather*}
D_M=D',\\
\forall k\in\{0,\dots,M-1\},\quad D_k\sim^{\pm}_{\mathrm{frag}}D_{k+1},
\end{gather*}
since step $k+1$ removes the single fragment $(i^\star,k+1)$. Composing those $k$ steps
as in Appendix~\ref{app:groupA} gives the stated guarantee.}

\subsection{The choice of the thresholds $(t_m)$}
\label{app:floor}
\usedin{sec:routeB}{Route B: prove DP directly for multiple fragments}

\paragraph{Scale against dispersion.}
Lemma~\ref{lem:sens-rep} involves the fragments only through $\tau_k$, which leaves two
designs. Each party fixes its own $t_m$, and at $t_m=t$ the user-level bound grows as
$\sqrt{M}$; or the parties agree on a joint budget $\sum_{m=1}^{M}t_m^2\le T^2$, and
\[
\tau_k\le\tau_M\le T
\qquad\Longrightarrow\qquad
\Delta_{k,\mathrm{rep}}(F)\le 2L_{k,\mathrm{rep}}T
\]
at every granularity, whatever $M$.

Only the noise level moves. $\Delta_1$ and $\Delta_k$ are homogeneous of degree one in
$(t_m)$, so a joint budget rescales both and leaves $\sigma_A/\sigma_B$ where it was.
Dispersion moves it, and what the budget saves in noise it pays in clipping.

\begin{linimpact}
\paragraph{Equal thresholds are the floor.}

\rmk{$\sigma_A$ and $\sigma_B$ are the noise levels of Route A and Route B. We show here
that their ratio is smallest when all thresholds $t_m$ are equal, for both ways of
combining the parties' releases (concatenation and the mean).}

The two sensitivities are
\[
\begin{aligned}
\text{concat.}&: &\Delta_1&=2\tau_1, &\quad \Delta_k&=2\tau_k,\\
\text{mean}&:    &\Delta_1&=\tfrac{2}{M}\tau_1, &\quad \Delta_k&=\tfrac{2}{M}s_k,
\end{aligned}
\]
For the mean, $\Delta_k$ follows from Theorem~\ref{thm:linear-sensitivity}.
It stays below the bound $2L_{k,\mathrm{rep}}\tau_k$, and
reaches it exactly when the $k$ largest thresholds are equal:
\[
\tfrac{2}{M}s_k\ \le\ 2L_{k,\mathrm{rep}}\tau_k .
\]
Both aggregates lie between one threshold and $k$ of them,
\begin{gather*}
\tau_1\le\tau_k\le\sqrt k\,\tau_1,\\
\tau_1\le s_k\le k\,\tau_1,
\end{gather*}
so
\begin{gather*}
\sqrt k\ \le\ k\,\tau_1/\tau_k\ \le\ k,\\
1\ \le\ k\,\tau_1/s_k\ \le\ k,
\end{gather*}
\begin{gather*}
\text{left ends}\iff t_{(1)}=\cdots=t_{(k)},\\
\text{right ends as }\ t_{(2)}/t_{(1)}\to0 .
\end{gather*}
\rmk{For both release forms, equal thresholds give the smallest possible
$\sigma_A/\sigma_B$.}
\end{linimpact}

\subsection{Proof of the noise ratio}
\label{app:cmp}
\usedin{sec:cmp}{Comparing the two routes under composition}

\textbf{Route A.} A Gaussian mechanism with sensitivity $\Delta$ and noise
$\mathcal{N}(0,\sigma^2I)$ is $\Delta^2/(2\sigma^2)$-zCDP
\citep[Prop.~1.6]{bunsteinke2016}. With $\Delta=\Delta_{1,\star}(F)$,
\[
\rho_{A,\mathrm{frag}}^{(1)}=\frac{\Delta_{1,\star}(F)^2}{2\sigma_A^2}.
\]
Adaptive composition adds zCDP parameters \citep[Lem.~2.3]{bunsteinke2016}, so for $T$
releases
\[
\rho_{A,\mathrm{frag}}^{(T)}
=\sum_{t=1}^{T}\rho_{A,\mathrm{frag}}^{(1)}
=T\,\frac{\Delta_{1,\star}(F)^2}{2\sigma_A^2}.
\]
Group privacy turns $\rho$-zCDP for $\sim^{\star}_{(1)}$ into $k^2\rho$-zCDP for
$\sim^{\star}_{(k)}$ \citep[Prop.~5.3]{bunsteinke2016}, hence
\[
\rho_{A,k}^{(T)}\le k^2\rho_{A,\mathrm{frag}}^{(T)}
=k^2T\,\frac{\Delta_{1,\star}(F)^2}{2\sigma_A^2}.
\]
Calibration to $\rho_k$:
\[
{\color{black}\sigma_A=k\Delta_{1,\star}(F)\sqrt{\frac{T}{2\rho_k}} .}
\]

\textbf{Route B.} With sensitivity $\Delta_{k,\star}(F)$ and noise $\sigma_B$, and no
group-privacy step since the guarantee is already on $\sim^{\star}_{(k)}$,
\[
\rho_{B,k}^{(1)}=\frac{\Delta_{k,\star}(F)^2}{2\sigma_B^2},
\qquad
\rho_{B,k}^{(T)}=T\,\frac{\Delta_{k,\star}(F)^2}{2\sigma_B^2},
\]
and calibration to $\rho_k$:
\[
{\color{black}\sigma_B=\Delta_{k,\star}(F)\sqrt{\frac{T}{2\rho_k}} .}
\]
Hence
\[
{\color{black}\frac{\sigma_A}{\sigma_B}
=\frac{k\Delta_{1,\star}(F)}{\Delta_{k,\star}(F)} .}
\]

\paragraph{Conversion to $(\varepsilon,\delta)$.} A $\rho$-zCDP guarantee is
$(\varepsilon,\delta)$-DP with $\varepsilon=\rho+2\sqrt{\rho\ln(1/\delta)}$
\citep[Prop.~1.3]{bunsteinke2016}. For the user-level case $k=M$ and a target
$(\varepsilon_{\mathrm{usr}},\delta_{\mathrm{usr}})$, set
$L:=\ln(1/\delta_{\mathrm{usr}})$:
\[
\varepsilon_{\mathrm{usr}}=\rho_M+2\sqrt{\rho_M L} .
\]
\[
{\color{black}\rho_M=\bigl(\sqrt{L+\varepsilon_{\mathrm{usr}}}-\sqrt{L}\bigr)^2 .}
\]
The factor $\sqrt{T/(2\rho_k)}$ is common to $\sigma_A$ and $\sigma_B$, so it
cancels in the ratio above; no $\delta$ factor enters before this final conversion.

\begin{linimpact}
{\color{black}
\paragraph{Add/remove.}
Under zero-padding, Theorem~1 gives
$\Delta_{k,\pm}(F)=\frac12\Delta_{k,\mathrm{rep}}(F)$.
By Proposition~1, the noise ratio is unchanged:
at equal thresholds, it remains $\sqrt{k}$
for concatenation and $1$ for the mean.
}
\end{linimpact}

\subsection{Sharp bounds for linear releases}
\label{app:linear-gap-bounds}

\begingroup\color{black}
\paragraph{Proof of Theorem~\ref{thm:extremal-calibration-gaps}.}
Let $\star\in\{\mathrm{rep},\pm\}$. By Theorem~\ref{thm:linear-sensitivity},
the single-fragment sensitivities are
\[
\begin{aligned}
\Delta_{1,\mathrm{rep}}(F)
&=2\max_{m\in\mathcal P}t_m\norm{A_m}_{\mathrm{op}}
=2b_{(1)},\\
\Delta_{1,\pm}(F)
&=\max_{m\in\mathcal P}t_m\norm{A_m}_{\mathrm{op}}
=b_{(1)}.
\end{aligned}
\]
The factor of two under replacement adjacency cancels in the sensitivity
ratio. Thus, for either adjacency,
\[
\frac{\Delta_{k,\star}(F)}{\Delta_{1,\star}(F)}
=\frac{1}{b_{(1)}}\max_{|S|=k}\max_{\norm{u}_2=1}
  \sum_{m\in S}t_m\norm{A_m^\top u}_2.
\]
Since $\norm{A_m^\top u}_2\leq\norm{A_m}_{\mathrm{op}}$
for every unit vector $u$,
\[
\begin{aligned}
\frac{\Delta_{k,\star}(F)}{\Delta_{1,\star}(F)}
&\leq\frac{1}{b_{(1)}}\max_{|S|=k}
  \sum_{m\in S}t_m\norm{A_m}_{\mathrm{op}}\\
&=\frac{1}{b_{(1)}}\max_{|S|=k}\sum_{m\in S}b_m
 =\frac{\sum_{j=1}^{k}b_{(j)}}{b_{(1)}}.
\end{aligned}
\]
This gives the upper bound.
Conversely, let $S\subseteq\mathcal P$ index the $k$ largest values of
$b_m$. For each $m\in S$, choose $v_m\in\mathbb R^{d_m}$ such that
\[
\norm{v_m}_2=t_m,\qquad\norm{A_mv_m}_2=b_m.
\]
Such vectors exist because the operator norm is attained on the unit
sphere. Since replacing $v_m$ by $-v_m$ preserves both equalities,
we can successively choose the signs of the vectors, in increasing
order of $m$, so that
\[
\left\langle A_mv_m,\sum_{\substack{j\in S\\j<m}}A_jv_j\right\rangle
\geq0.
\]
This is possible because changing the sign of $v_m$ reverses that inner product.
Expanding the squared norm gives
\[
\begin{aligned}
\left\|\sum_{m\in S}A_mv_m\right\|_2^2
&=\sum_{m\in S}\norm{A_mv_m}_2^2\\
&\quad+2\sum_{m\in S}
  \left\langle A_mv_m,\sum_{\substack{j\in S\\j<m}}A_jv_j\right\rangle\\
&\geq\sum_{m\in S}\norm{A_mv_m}_2^2
 =\sum_{j=1}^{k}b_{(j)}^2.
\end{aligned}
\]
Moreover, for every unit vector $u$, the Cauchy--Schwarz inequality gives
\[
u^\top\sum_{m\in S}A_mv_m
\leq\sum_{m\in S}t_m\norm{A_m^\top u}_2.
\]
Maximizing over $u$ and applying Euclidean norm duality yields
\[
\left\|\sum_{m\in S}A_mv_m\right\|_2
\leq\max_{\norm{u}_2=1}
  \sum_{m\in S}t_m\norm{A_m^\top u}_2.
\]
Consequently, by Theorem~\ref{thm:linear-sensitivity},
\[
\begin{aligned}
\frac{\Delta_{k,\star}(F)}{\Delta_{1,\star}(F)}
&\geq\frac{1}{b_{(1)}}\left\|\sum_{m\in S}A_mv_m\right\|_2\\
&\geq\frac{\sqrt{\sum_{j=1}^{k}b_{(j)}^2}}{b_{(1)}}.
\end{aligned}
\]
This gives the lower bound.
Combining both inequalities,
\[
\frac{\sqrt{\sum_{j=1}^{k}b_{(j)}^2}}{b_{(1)}}\leq
\frac{\Delta_{k,\star}(F)}{\Delta_{1,\star}(F)}
\leq\frac{\sum_{j=1}^{k}b_{(j)}}{b_{(1)}}.
\]
By Proposition~\ref{prop:noise-ratio},
\[
\frac{\sigma_A}{\sigma_B}
=\frac{k\Delta_{1,\star}(F)}{\Delta_{k,\star}(F)},
\]
which yields
\[
\frac{k b_{(1)}}{\sum_{j=1}^{k}b_{(j)}}
\leq\frac{\sigma_A}{\sigma_B}
\leq\frac{k b_{(1)}}{\sqrt{\sum_{j=1}^{k}b_{(j)}^2}}.
\]
To establish tightness, consider weighted summation with equal embedding
dimensions,
\[
F(H_i)=\sum_{m=1}^{M}\frac{b_m}{t_m}h_{i,m}.
\]
The contributions can be aligned in a common direction, and
Theorem~\ref{thm:linear-sensitivity} gives
\[
\frac{\Delta_{k,\star}(F)}{\Delta_{1,\star}(F)}
=\frac{\sum_{j=1}^{k}b_{(j)}}{b_{(1)}}.
\]
Hence, the lower bound on the calibration ratio is attained.

For weighted concatenation,
\[
F(H_i)=\bigoplus_{m=1}^{M}\frac{b_m}{t_m}h_{i,m},
\]
the contributions lie in mutually orthogonal subspaces, yielding
\[
\frac{\Delta_{k,\star}(F)}{\Delta_{1,\star}(F)}
=\frac{\sqrt{\sum_{j=1}^{k}b_{(j)}^2}}{b_{(1)}}.
\]
Hence, the upper bound is attained. Both bounds are therefore tight
over the class of linear releases.\hfill$\square$
\par\endgroup

\app{Experimental and implementation details}{app:impl}

Appendix~\ref{app:protocols} gives the protocols behind \S4 and \S7,
Appendix~\ref{app:attack-detail} the full inference results, and
Appendices~\ref{app:dptables} and~\ref{app:scaling} give the full calibration
results.

\subsection{Experimental protocols and implementation details}
\label{app:protocols}

\subsubsection{Cross-fragment inference experiments}
\label{app:attack}

\paragraph{Normalization and noise injection.}
Embeddings are z-scored per dimension on the auxiliary
split before adding Gaussian noise,
$\widetilde h = h + \sigma\xi$, where $\xi \sim \mathcal N(0,I)$.
The target noise is calibrated from the clipping
threshold and sensitivity as in \S6.
Side noise $\sigma_{\mathcal P_{\mathrm{side}}}$ is swept independently from $0$ to $9.8$, which corresponds to $\varepsilon_{\mathcal P_{\mathrm{side}}}$ from $\infty$ down to $2$.

\paragraph{Training and controls.}
For Table~\ref{tab:cross-party-granularity}, an MLP decoder and learned prior use $16$-dimensional embeddings; fragment dimensions are $(8,8,7,7)$ / $(6,6,6,5)$ for Breast Cancer / Credit Card. At $\varepsilon_0=16$ / $64$, $\rho_0=3.43$ / $28.1$. The target budget is $\rho_0$ initially, then $\rho_0/4$; successive rows reinforce one more side. Clean ceilings are $0.86$ / $0.94$; raw inversion $R^2<0$. Seed s.d.\ is $\le0.11$ (gain: $\le0.11$ / $0.05$). At $\varepsilon_0=4$, $R^2\le0.04$.

The decoder and correlated prior are trained sequentially
using squared error on auxiliary samples.
These conditional-mean estimates need not yield the
optimal reconstruction when the decoder is nonlinear.

The side-only baseline is trained separately to predict
the clean target embedding from noisy side embeddings.
It is not obtained by removing an input from the
trained prior.

\paragraph{Architectures and optimization.}
{\color{black}On CIFAR-10, the attack uses the layer2 \add{or layer3} target embedding (3,136 \add{or 2,048} dimensions; \add{outputs of the second and third of the four ResNet-18 stages, cut points each party is free to choose in split learning}), a spatial-upsampling decoder, and
a five-layer convolutional prior. Training uses 16,000
auxiliary pairs, evaluated on 1,024 held-out test pairs, with 180 prior epochs.} \add{Table~\ref{tab:attack-cifar-psnr} reports the PSNR, with $\sigma_{\mathrm{target}}=4$ and $\sigma_{\mathrm{side}}\in\{1,4\}$ on z-scored embeddings.}

{\color{black}On Credit, the features are split across four parties, and the target embedding has 10 dimensions.}
Both networks are MLPs, with a three-layer prior.
Training uses 2,000 auxiliary pairs, with 6,000 held-out
pairs, for 15 epochs per stage.
{\color{black}This protocol differs from the tabular experiments of Section~4, which use
two parties (VertiBench partition) and report $R^2$: the Credit results in this appendix
use one target party and three side parties, and report accuracy within a tolerance of $0.2$
for \texttt{LIMIT\_BAL} and macro-$F_1$ for the categorical attributes,
with $\varepsilon_{\mathrm{target}}\in\{1,30,100\}$.}

All networks use Adam ($10^{-3}$, batch size 64).
The decoder is frozen before training the prior.
Noise is sampled once per auxiliary sample and kept
fixed across epochs.

\begin{algorithm}[H]
\caption{\mdseries\textbf{Two-stage cross-fragment inference attack}}
\label{alg:cross-fragment-attack}
\begin{algorithmic}[1]
\Require auxiliary users $\mathcal A$, attacked user $i\notin\mathcal A$, target
party $m^\star$, side parties $\mathcal P_{\mathrm{side}}$, encoders $\{\phi_m\}_{m\in\mathcal P}$, noisy released
embeddings $\widetilde h_i^{(m^\star)}$ and $\widetilde H_{i,\mathcal P_{\mathrm{side}}}$
\Statex
\Statex \emph{Stage 1 -- train target decoder}
\For{$a\in\mathcal A$}
  \State compute $h_a^{(m^\star)}\gets \phi_{m^\star}(x_a^{(m^\star)})$
\EndFor
\State train $g_\theta$ on $(h_a^{(m^\star)},x_a^{(m^\star)})_{a\in\mathcal A}$
\State freeze $g_{\theta^\star}$
\Statex
\Statex \emph{Stage 2 -- train correlated prior}
\For{$a\in\mathcal A$}
  \State retrieve noisy inputs $\widetilde h_a^{(m^\star)}$ and
  $\widetilde H_{a,\mathcal P_{\mathrm{side}}}$
\EndFor
\State train $q_\psi$ to predict $h_a^{(m^\star)}$ from
$(\widetilde h_a^{(m^\star)},\widetilde H_{a,\mathcal P_{\mathrm{side}}})_{a\in\mathcal A}$
\State freeze $q_{\psi^\star}$
\Statex
\Statex \emph{Attack time -- held-out user}
\State observe only $\widetilde h_i^{(m^\star)}$ and $\widetilde H_{i,\mathcal P_{\mathrm{side}}}$
\State $\widehat h_i^{(m^\star)}
\gets q_{\psi^\star}(\widetilde h_i^{(m^\star)},\widetilde H_{i,\mathcal P_{\mathrm{side}}})$
\State \Return $\widehat x_i^{(m^\star)}
\gets g_{\theta^\star}(\widehat h_i^{(m^\star)})$
\end{algorithmic}
\end{algorithm}

\subsubsection{DP calibration and utility experiments}
\label{app:dpsettings}

The datasets, models, and release structures are
described in \S7.1.

\paragraph{Accounting.}
We use the zCDP accountant from \hyperlink{sec:cmp}{the comparison under composition},
composing privacy costs over $T$ releases.

For HAPT and CIFAR-10, each user contributes once
per epoch, so $T$ equals the epoch count.
CIFAR-10 with public pretraining uses $T=20$ private
fine-tuning epochs.

\paragraph{Clipping and effective noise.}
We use equal clipping thresholds $t_m=t$, which
minimize $\sigma_A/\sigma_B$, except in Section~\ref{sec:het-thresholds}.
CIFAR-10 uses $t=3$. HAPT reports $\sigma_A/t$
and $\sigma_B/t$, independently of $t$.

The effective noise reaching the classifier is
$\sigma_{\mathrm{eff}}=\sigma/\sqrt{M}$ for
concatenated releases with averaging, and
$\sigma_{\mathrm{eff}}=\sigma$ for mean releases.

\paragraph{Normalized utility.}
Table~\ref{tab:exp-hapt-scaling} compares the privacy budgets needed
to reach fixed utility levels. We normalize utility as
\[
100 \times
\frac{\mathrm{metric}-\mathrm{floor}}
     {\mathrm{nonprivate}-\mathrm{floor}},
\]
where \emph{floor} is the best constant predictor
and \emph{nonprivate} is the result without noise,
both evaluated for each $M$.
We report the budgets required to reach
$60\%$, $70\%$, and $80\%$ normalized utility.

\subsection{Cross-fragment inference: additional results}
\label{app:attack-detail}

\subsubsection{Reconstruction performance}
\label{app:recon}

\paragraph{CIFAR-10.}
For the target-only and target+side attacks at two side noise levels,
$\sigma_{\mathcal P_{\mathrm{side}}}=0$ and $1$, side embeddings
substantially improve reconstruction in both settings, consistent with the visual example in
Section~4. No attacked test fragment overlaps an auxiliary training fragment.

\begin{figure}[h]
\centering
\includegraphics[width=0.72\columnwidth]{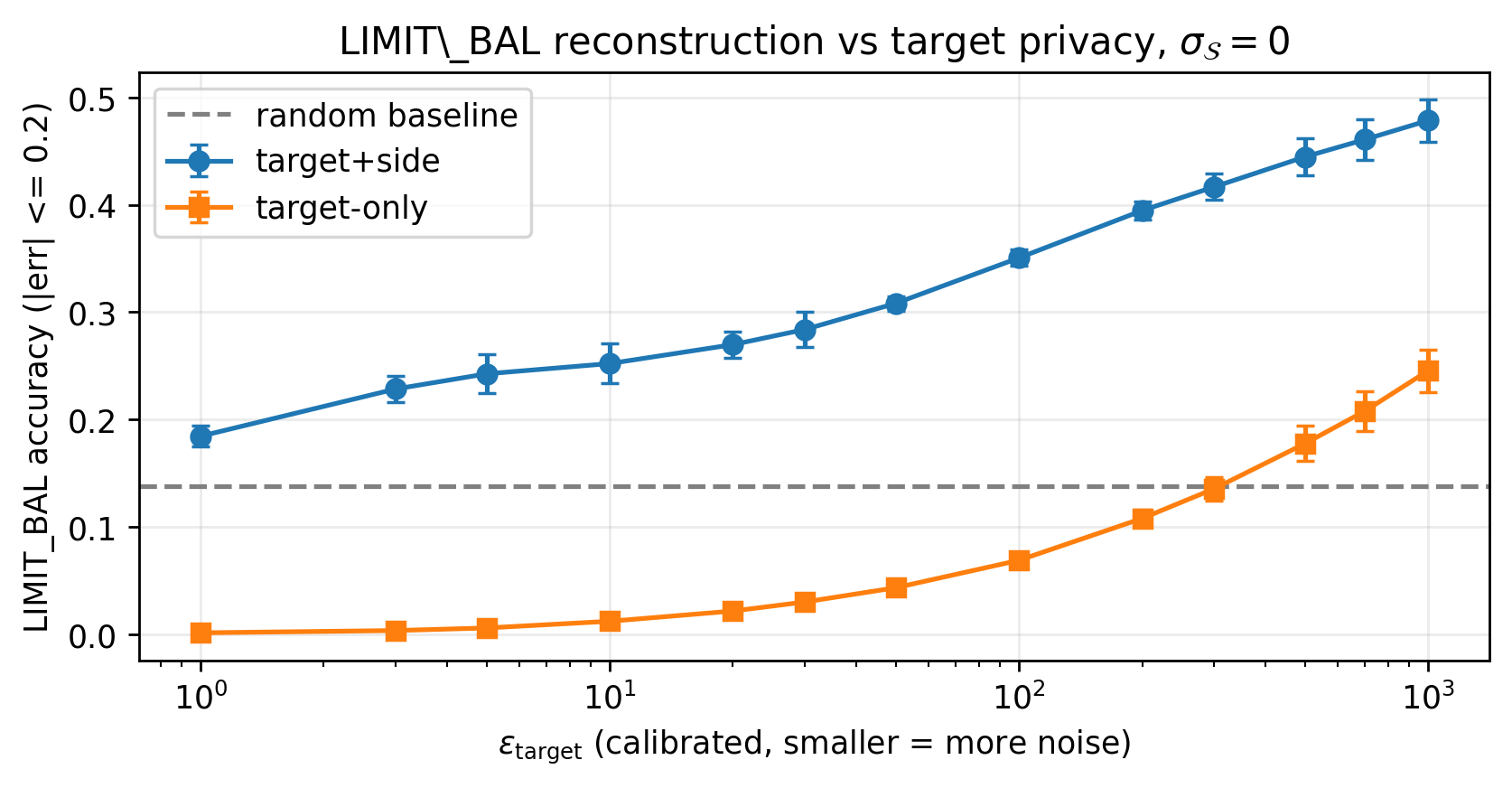}
\caption{\mdseries\textbf{Effect of the target privacy budget on reconstruction of Credit's
\texttt{LIMIT\_BAL} attribute.}}
\label{fig:attack-credit-eps}
\end{figure}

\paragraph{Credit: continuous attribute.}
\texttt{LIMIT\_BAL} reconstruction accuracy is measured using a tolerance of $0.2$ on the normalized target value. The random baseline is
$0.138$, obtained by sampling a training row at random.
Figure~\ref{fig:attack-credit-eps} compares target-only and target+side reconstruction across
target privacy budgets, with clean side embeddings ($\sigma_{\mathcal P_{\mathrm{side}}}=0$). The side
embeddings improve reconstruction at every point in the budget range.

\paragraph{Credit: categorical attributes.}
We next evaluate \texttt{SEX}, \texttt{EDUCATION}, and \texttt{MARRIAGE} using macro-$F_1$.
Table~\ref{tab:attack-credit-discrete} shows the gain from side embeddings across target
privacy budgets. Gains are consistent for \texttt{MARRIAGE}, modest for \texttt{SEX}, and decrease with the target budget for \texttt{EDUCATION}.

\begin{table}[h]
\centering\footnotesize
\caption{\mdseries\textbf{Categorical Credit reconstruction with and without side embeddings across target
budgets.}}
\label{tab:attack-credit-discrete}
\begin{tabular}{@{}lrccc@{}}
\hline
Column & $\varepsilon_{\mathrm{target}}$ & target-only & target+side & gain\\
\hline
\texttt{SEX}       & 1   & $0.487$ & $0.501$ & $+0.014$\\
\texttt{SEX}       & 30  & $0.507$ & $0.526$ & $+0.019$\\
\texttt{SEX}       & 100 & $0.539$ & $0.574$ & $+0.035$\\
\texttt{EDUCATION} & 1   & $0.226$ & $0.323$ & $+0.097$\\
\texttt{EDUCATION} & 30  & $0.264$ & $0.302$ & $+0.038$\\
\texttt{EDUCATION} & 100 & $0.310$ & $0.314$ & $+0.004$\\
\texttt{MARRIAGE}  & 1   & $0.245$ & $0.357$ & $+0.112$\\
\texttt{MARRIAGE}  & 30  & $0.311$ & $0.401$ & $+0.090$\\
\texttt{MARRIAGE}  & 100 & $0.382$ & $0.490$ & $+0.108$\\
\hline
\end{tabular}
\end{table}

\subsubsection{Heterogeneous side protection}
\label{app:hetside}

\begin{figure}[h]
\centering
\includegraphics[width=0.72\columnwidth]{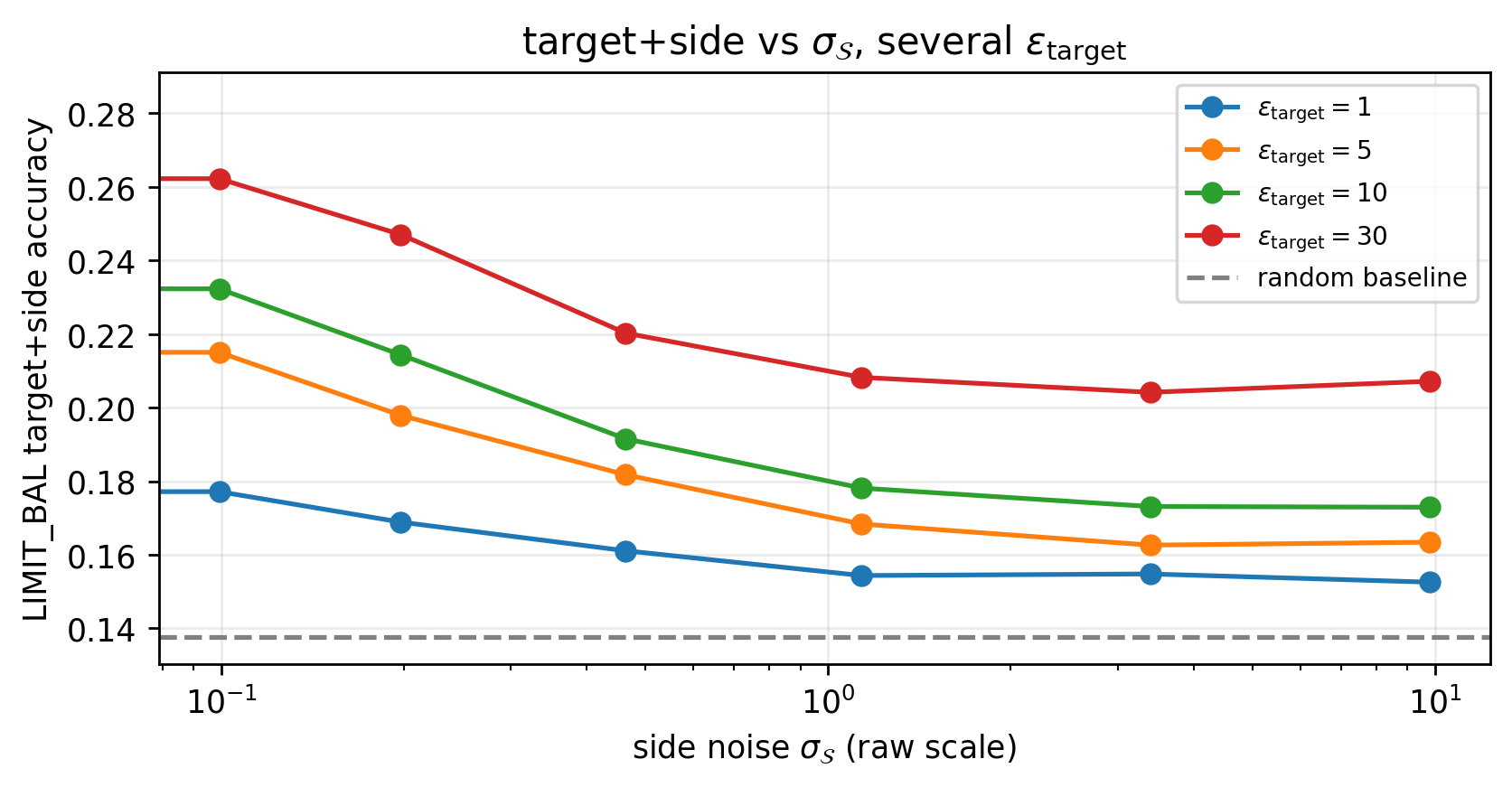}
\caption{\mdseries\textbf{Effect of side-party noise on reconstruction at four target privacy budgets.}}
\label{fig:attack-credit-multieps}
\end{figure}

At $\varepsilon_{\mathrm{target}}=30$ ($5$ seeds; random baseline $0.138$), increasing the side-party noise lowers the side-only attack from $0.338$ without side noise to $0.159$, while target+side stays at $0.204$--$0.207$. The target-only baseline remains $0.027$ over the whole sweep, below the random baseline.
Figure~\ref{fig:attack-credit-multieps} extends the target+side results to four target privacy
budgets.

As side noise increases, side-only accuracy approaches the random baseline, while target+side accuracy decreases more slowly and stabilizes around $0.205$. Similar trends hold across target budgets, with lower accuracy under stronger target protection.

\subsubsection{Highest-correlation partition}
\label{app:beta1}

We repeat the experiments of Section~4 using the highest-correlation vertical partition ($\beta=1$) of VertiBench. Table~\ref{tab:attack-feat-beta1} shows that incorporating side embeddings improves reconstruction under this partition as well, with substantially larger gains for some features, particularly on Breast Cancer.

\begin{table}[H]
\begingroup\color{black}
\centering\footnotesize\setlength{\tabcolsep}{4pt}
\caption{\textcolor{black}{\textbf{Target-feature reconstruction with unprotected side embeddings ($\varepsilon_{\mathcal P_{\mathrm{side}}}=\infty$) under the highest-correlation partition ($\beta=1$).} \mdseries Same features and conventions as Table~\ref{tab:attack-feat-summary}; averaged over three seeds ($\delta=10^{-5}$).}}
\label{tab:attack-feat-beta1}
\resizebox{\columnwidth}{!}{\begin{tabular}{@{}lccccccc@{}}\toprule
 & & \multicolumn{2}{c}{$\varepsilon_{\mathrm{target}}=4$} & \multicolumn{2}{c}{$\varepsilon_{\mathrm{target}}=16$} & \\
\cmidrule(lr){3-4}\cmidrule(lr){5-6}
Dataset, feature & \shortstack{raw\\$R^2$} & \shortstack{target-\\only} & \shortstack{target\\+side} & \shortstack{target-\\only} & \shortstack{target\\+side} & \shortstack{side-\\only}\\
\midrule
Breast Cancer, \texttt{mean\_radius} & $1.00$ & $0.03$ & $0.74$ & $0.30$ & $0.75$ & $0.74$\\
Credit Card, \texttt{LIMIT\_BAL} & $0.31$ & $-0.04$ & $0.23$ & $0.00$ & $0.29$ & $0.25$\\
Gas Sensor, sensor 16, decay transient & $1.00$ & $-0.11$ & $0.81$ & $0.04$ & $0.85$ & $0.85$\\
Breast Cancer, \texttt{mean\_texture} & $0.89$ & $0.03$ & $0.58$ & $0.11$ & $0.58$ & $0.58$\\
Credit Card, \texttt{AGE} & $0.03$ & $-0.20$ & $-0.15$ & $-0.15$ & $-0.07$ & $-0.15$\\
Gas Sensor, sensor 2, norm.\ $\Delta R$ & $0.01$ & $-0.47$ & $0.26$ & $-0.21$ & $0.28$ & $0.28$\\
\bottomrule
\end{tabular}}
\endgroup
\end{table}

\input{tables/tab_priorwork_appendix}

\begin{table}[htbp]
\centering\small\setlength{\tabcolsep}{5pt}
\caption{\mdseries\textbf{\add{CIFAR-10 inversion, PSNR (dB) on 1,024 test images}} \add{(mean over three seeds, one for layer3 with $\sigma_{\mathrm{side}}=\sigma_{\mathrm{target}}$).}}
\label{tab:attack-cifar-psnr}
\begin{tabular}{@{}llcccc@{}}
\hline
\add{Layer} & & \multicolumn{2}{c}{\add{Target-only}} & & \\
\cmidrule(lr){3-4}
 & & \add{raw} & \add{prior} & \add{Target+side} & \add{Side-only}\\
\hline
\add{layer2} & \add{$\sigma_{\mathrm{side}}<\sigma_{\mathrm{target}}$} & \add{9.60} & \add{16.58} & \add{17.12} & \add{15.13}\\
 & \add{$\sigma_{\mathrm{side}}=\sigma_{\mathrm{target}}$} & \add{9.50} & \add{16.59} & \add{16.34} & \add{13.56}\\
\add{layer3} & \add{$\sigma_{\mathrm{side}}<\sigma_{\mathrm{target}}$} & \add{6.52} & \add{14.57} & \add{15.54} & \add{14.77}\\
 & \add{$\sigma_{\mathrm{side}}=\sigma_{\mathrm{target}}$} & \add{6.54} & \add{14.58} & \add{14.61} & \add{13.28}\\
\hline
\end{tabular}
\end{table}

\FloatBarrier
\subsection{DP calibration cost and release structure}
\label{app:dptables}

The following subsections provide the detailed calibration results underlying \S7:
comparison at equal privacy budget, at equal injected noise, and under separate or aggregate
releases.

\begin{table}[htbp]
\centering\footnotesize
\caption{\mdseries\textbf{LASER-VFL on HAPT with absent fragments} ($M=4$, $T=2$, route B, separate release, 3 seeds).}
\label{tab:laser-missfrag}
\begin{tabular}{@{}rr@{\hskip 10pt}rr@{\hskip 10pt}rr@{}}
\hline
& & \multicolumn{2}{c}{$\sigma/t$} & \multicolumn{2}{c}{accuracy (\%)}\\
$\varepsilon_{\mathrm{usr}}$ & parties present & $\Delta_M$ & $\Delta_k$
& $\Delta_M$ & $\Delta_k$\\
\hline
$30$ & $2$ & $1.31$ & $0.93$ & $38.8 \pm 1.6$ & $39.9 \pm 1.6$\\
     & $3$ & $1.31$ & $1.14$ & $43.5 \pm 2.0$ & $46.1 \pm 1.0$\\
     & $4$ & $1.31$ & $1.31$ & \multicolumn{2}{c}{$45.5 \pm 0.6$}\\
\hline
$10$ & $2$ & $3.21$ & $2.27$ & $32.1 \pm 1.7$ & $33.0 \pm 2.2$\\
     & $3$ & $3.21$ & $2.78$ & $35.3 \pm 0.8$ & $38.1 \pm 0.4$\\
     & $4$ & $3.21$ & $3.21$ & \multicolumn{2}{c}{$35.2 \pm 0.6$}\\
\hline
$5$  & $2$ & $5.97$ & $4.22$ & $29.8 \pm 1.1$ & $31.3 \pm 1.2$\\
     & $3$ & $5.97$ & $5.17$ & $32.4 \pm 1.4$ & $33.1 \pm 1.6$\\
     & $4$ & $5.97$ & $5.97$ & \multicolumn{2}{c}{$26.7 \pm 1.6$}\\
\hline
$3$  & $2$ & $9.60$ & $6.79$ & $27.7 \pm 1.0$ & $29.5 \pm 1.3$\\
     & $3$ & $9.60$ & $8.32$ & $23.5 \pm 0.3$ & $26.9 \pm 0.6$\\
     & $4$ & $9.60$ & $9.60$ & \multicolumn{2}{c}{$19.6 \pm 0.9$}\\
\hline
\end{tabular}
\end{table}

\subsubsection{Published split-VFL mechanisms}

As discussed in Section~\ref{sec:exp-existing}, a fair comparison of published split-VFL mechanisms requires distinguishing their original privacy guarantees from those obtained under a common protection scope. Table~\ref{tab:baselines-stated} summarizes the original setting of each mechanism, including its privacy guarantee, server-side fusion scheme, and associated user-level embedding privacy budget. This serves as the basis for comparing mechanisms under matched privacy budgets in the main text.

\subsubsection{Re-implementation choices in Table~\ref{tab:baselines-cifar}}
\label{app:reimpl}

We retain each paper's release structure, noise location, and server aggregation. All settings are identical between Routes A and B except for $\sigma$. The following implementation choices apply to both routes.
\begin{itemize}
\item \textbf{VAFL, OPUS-VFL.} Linear server head for VAFL and hidden layer of width $64$ for OPUS-VFL.
\item \textbf{MFVFL-DP.} Eqs.~7--13 yield chance-level accuracy even without noise. We replace tensor purification with a small learned server-side map applied to the stacked releases.
\item \textbf{VIM.} We follow the official training settings, use per-example clipping, and rescale the releases by $\min(1,3/(\sigma t))$. This post-processing leaves the DP guarantee unchanged. We select $3$ over $1$ based on fine-tuned test accuracy.
\item \textbf{VFLAIR.} The active party keeps its block local. In the cells marked with $^{\ddagger}$, the noisy releases carry almost no predictive signal, explaining why B$-$A is close to zero.
\end{itemize}
For most methods, $\sigma_A/\sigma_B=2$, except for OPUS-VFL ($2.20$ at $\varepsilon_{\mathrm{usr}}=5.3$) and VFLAIR ($1.73$). B$-$A can be negative when training from scratch at $\varepsilon_{\mathrm{usr}}=106.5$: noise is added only during training, and stronger noise under Route A can lead to slightly better accuracy on noise-free test embeddings.

\subsubsection{Matched privacy budgets}
\label{app:budgets}

Table~\ref{tab:exp-hapt-calibration-release} reports the HAPT and CIFAR-10 noise scales and route--release
utilities at equal privacy budgets, complementing the calibration comparisons in
Section~\ref{sec:exp-cost}.

\begin{table*}[!t]
\begin{minipage}[t]{0.48\textwidth}
\centering\footnotesize
\setlength{\tabcolsep}{2.5pt}
\caption{\mdseries\textbf{HAPT and CIFAR-10 noise scales and utility at equal privacy budgets under lifted and direct
calibration}, for per-party (\textsc{conc}) and aggregate (\textsc{mean}) releases. CIFAR-10 is trained without
public pretraining; the number of epochs is given for each block.}
\label{tab:exp-hapt-calibration-release}
\begin{tabular}{@{}rcccccc@{}}
\hline
$\varepsilon_{\mathrm{usr}}$ & $\sigma_A/t$ & $\sigma_B/t$ & \textsc{conc} A & \textsc{conc} B
& \textsc{mean} A & \textsc{mean} B\\
\hline
\multicolumn{7}{@{}l}{\textit{HAPT}}\\
10 & 32.1 & 16.1 & 21.2 & 29.2 & 29.1 & 29.1\\
30 & 13.1 & 6.6 & 33.7 & 49.8 & 50.6 & 50.6\\
100 & 5.6 & 2.8 & 50.8 & 81.7 & 80.8 & 80.8\\
300 & 2.8 & 1.4 & 81.6 & 89.7 & 89.3 & 89.2\\
1000 & 1.4 & 0.7 & 89.5 & 91.3 & 91.8 & 91.4\\
10000 & 0.4 & 0.2 & 92.3 & 94.1 & 93.7 & 93.6\\
\hline
\multicolumn{7}{@{}l}{\textit{CIFAR-10, 20 epochs}}\\
10 & 20.3 & 10.2 & 60.0 & 61.1 & 61.2 & 61.2\\
30 & 8.3 & 4.1 & 61.6 & 63.0 & 63.2 & 62.9\\
\cline{1-7}
\multicolumn{7}{@{}l}{\textit{CIFAR-10, 100 epochs}}\\
100 & 7.9 & 3.9 & 68.3 & 67.3 & 67.1 & 67.1\\
300 & 4.0 & 2.0 & 67.3 & 69.9 & 69.7 & 69.7\\
1000 & 2.0 & 1.0 & 69.8 & 77.0 & 76.8 & 76.8\\
3000 & 1.1 & 0.6 & 76.3 & 82.7 & 82.8 & 82.8\\
10000 & 0.6 & 0.3 & 81.7 & 87.2 & 87.1 & 87.1\\
\hline
\end{tabular}
\end{minipage}\hfill
\begin{minipage}[t]{0.48\textwidth}
\centering\footnotesize
\caption{\mdseries\textbf{HAPT}, $M=4$, separate releases, without public pretraining, $T=50$.}
\label{tab:app-scaling-k}
\makebox[\linewidth][c]{%
\begin{tabular}{@{}rcccrr@{}}
\hline
$k$ & $\sigma_A/t$ & $\sigma_B/t$ & $\sqrt{k}$ & A & B\\
\hline
\multicolumn{6}{@{}l}{$\varepsilon_{\mathrm{usr}}=30$}\\
1 & 3.28 & 3.28 & 1.00 & 79.03 & 79.05\\
2 & 6.56 & 4.64 & 1.41 & 46.56 & 61.54\\
3 & 9.84 & 5.68 & 1.73 & 35.60 & 50.03\\
4 & 13.12 & 6.56 & 2.00 & 29.42 & 46.56\\
\multicolumn{6}{@{}l}{$\varepsilon_{\mathrm{usr}}=100$}\\
1 & 1.40 & 1.40 & 1.00 & 89.84 & 89.84\\
2 & 2.79 & 1.97 & 1.41 & 81.64 & 87.38\\
3 & 4.19 & 2.42 & 1.73 & 69.34 & 83.65\\
4 & 5.58 & 2.79 & 2.00 & 50.79 & 81.64\\
\hline
\end{tabular}%
}
\medskip
\centering\footnotesize
\caption{\mdseries\textbf{CIFAR-10 under partial observation}, without public pretraining, $T=100$.}
\label{tab:app-missfrag}
\setlength{\tabcolsep}{3pt}
\makebox[\linewidth][c]{%
\begin{tabular}{@{}rlcc@{\hspace{10pt}}rlcc@{}}
\hline
\multicolumn{4}{c}{$\varepsilon_{\mathrm{usr}}=10$} & \multicolumn{4}{c}{$\varepsilon_{\mathrm{usr}}=30$}\\
$k$ & calib. & $\sigma$ & acc. & $k$ & calib. & $\sigma$ & acc.\\
\hline
2 & $\Delta_M$ & 68.15 & 48.69 & 2 & $\Delta_M$ & 27.82 & 66.73\\
2 & $\Delta_k$ & 48.19 & 61.12 & 2 & $\Delta_k$ & 19.67 & 73.14\\
3 & $\Delta_M$ & 68.15 & 52.27 & 3 & $\Delta_M$ & 27.82 & 76.12\\
3 & $\Delta_k$ & 59.02 & 61.70 & 3 & $\Delta_k$ & 24.09 & 79.06\\
4 & $\Delta_M{=}\Delta_k$ & 68.15 & 60.53 & 4 & $\Delta_M{=}\Delta_k$ & 27.82 & 80.94\\
\hline
\end{tabular}%
}
\end{minipage}
\end{table*}

\subsubsection{Matched injected noise}
\label{app:collapse}

The CIFAR-10 results in Table~\ref{tab:exp-hapt-calibration-release} (100 epochs) can be compared at matched $\sigma_{\mathrm{eff}}$ instead of matched budgets.
Since Route A injects twice the noise of Route B at a given budget under \textsc{conc},
matching means pairing \textsc{conc} Route A at the next budget up with \textsc{conc} Route B
and both \textsc{mean} routes at the lower budget. The four arms then agree to within $1.1$ accuracy points, well below
the $3.2$-point seed spread of a single configuration: the difference seen in Section~\ref{sec:cost-multifragment} is an
accounting effect, not a difference between learning problems.

\subsubsection{Pretraining protocol for the small-budget HAPT experiment}
\label{app:loweps-hapt}

The small-budget HAPT experiment in Section~\ref{sec:exp-cost} initializes the four feature extractors from public HAR-AAL
\citep{davis2016aal}, which reaches $85.9\%$ on that dataset's own test split, within
$0.3$ points of a centralized logistic regression over all $560$ features. We rescale each
extractor's output so that its embedding norm matches the clipping threshold $t$: a public
checkpoint whose norms exceed $t$ loses most of its contribution, and the gradient flowing
back into it, to clipping. The private phase uses SGD at batch size $128$, the learning
rate tuned on a validation split, and ten seeds.
We screened HAR-AAL and HAPT for matching records and windows and found none.

\subsection{Results without public pretraining}
\label{app:nopretrain}

This appendix reports matched-noise controls and additional results without public
pretraining, complementing the comparisons in the main text.

\paragraph{Matched-noise control without public pretraining.}

\begin{figure}[H]
\centering
\includegraphics[width=\columnwidth]{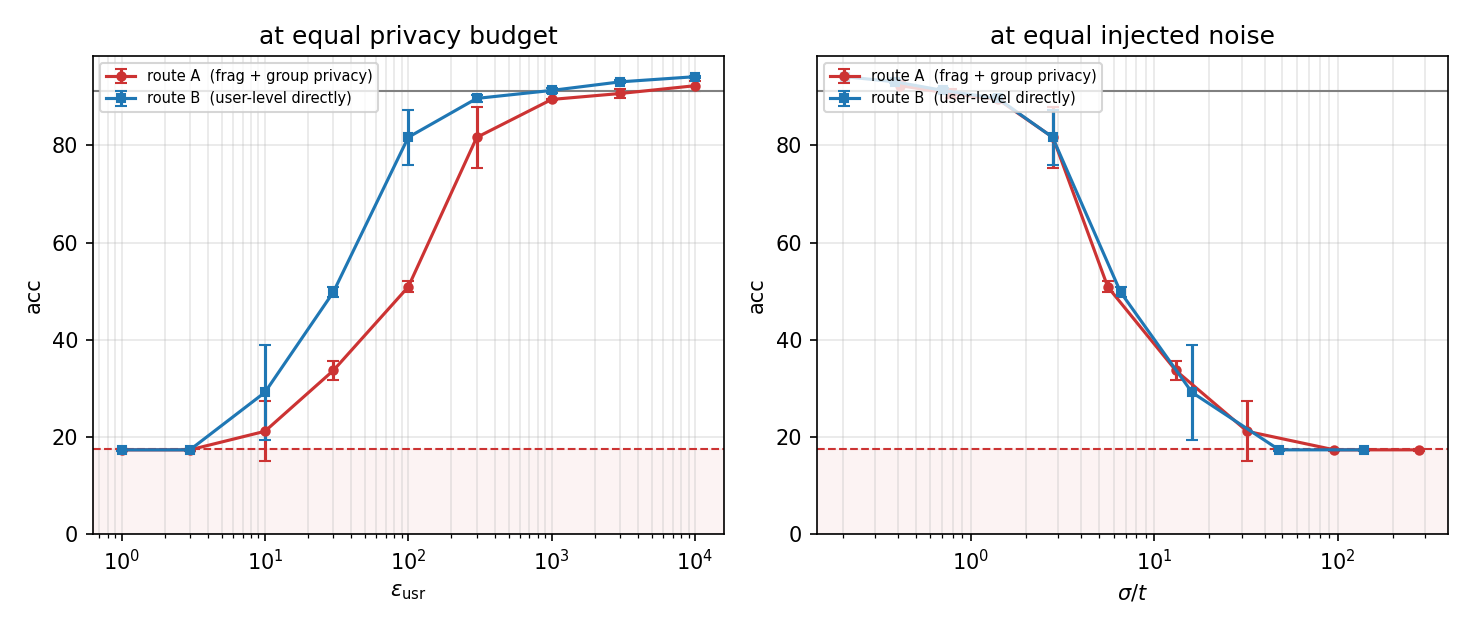}
\caption{\mdseries\textbf{HAPT}, $M=4$, separate releases, without public pretraining. Left: utility at the
same target budget. Right: utility as a function of the noise reaching the classifier.}
\label{fig:app-matched-noise}
\end{figure}

\begin{table*}[!t]
\centering\scriptsize
\setlength{\tabcolsep}{2pt}
\hyphenpenalty=10000\exhyphenpenalty=10000
\caption{\mdseries\textbf{Privacy units and adjacency relations in the DP-VFL works discussed in \S2.} ``Extent not stated'' indicates unclear cross-party coverage; ``No VFL unit specified'' indicates an unspecified protected data item. ``Cross-party sample'' need not include the label. Other absence markers reflect our extraction.}
\label{tab:audit}
\begin{tabular}{@{}>{\raggedright\arraybackslash}p{0.115\textwidth}>{\centering\arraybackslash}p{0.065\textwidth}>{\raggedright\arraybackslash}p{0.22\textwidth}>{\raggedright\arraybackslash}p{0.135\textwidth}>{\raggedright\arraybackslash}p{0.125\textwidth}>{\raggedright\arraybackslash}p{0.12\textwidth}>{\raggedright\arraybackslash}p{0.15\textwidth}@{}}
\hline
Work & Split VFL & Protected unit & Adjacency relation & Group privacy & Fragment-to-user & Partially observed users\\
\hline
\multicolumn{7}{@{}l}{\emph{Local fragment}}\\
\citet{wang2020hybrid} & Unclear & Party entry & Replacement & Not reported & Not reported & Not specified\\
\citet{zhu2023pivodl} & No & Gradient and Hessian pair & Replacement & Not reported & Not reported & Not addressed\\
\citet{cohenaddad2023primitives} & No & Party row & Replacement & Coordinates to local row & Not reported & Hybrid case in appendix\\
\citet{li2023differentially} & No & Party user record & Add/remove & Not reported & Not reported & Not addressed\\
\citet{tang2025data} & No & Feature block & Replacement & Not reported & Reported & Missing feature blocks\\
\multicolumn{7}{@{}l}{\emph{Cross-party sample}}\\
\citet{wu2024practical} & Yes & Sample & Other relation & Not reported & Not reported & Not addressed\\
\citet{wang2023unified} & Yes & Sample & Replacement & Not reported & Not reported & Not addressed\\
\citet{zhang2025dpzv} & Yes & Sample & Replacement & Not reported & Not reported & Not addressed\\
\multicolumn{7}{@{}l}{\emph{Feature / entry / label / embedding}}\\
\citet{chen2022vertically} & No & Local entry & Replacement & Not reported & Not reported & Not addressed\\
\citet{yang2022differentially} & Yes & Label & Replacement & Not reported & Not reported & Not addressed\\
\citet{peng2021differentially} & No & Embedding & Add/remove & Not reported & Not reported & Not specified\\
\citet{tian2024federboost} & No & Local element & Replacement & Not reported & Not reported & Not specified\\
\citet{li2022opboost} & No & Feature value & Other relation & Not reported & Not reported & Not addressed\\
\citet{takahashi2023eliminating} & No & Label & Replacement & Not reported & Not reported & Not addressed\\
\citet{zhang2025dptbvfl} & No & Feature value & Other relation & Not reported & Not reported & Not addressed\\
\multicolumn{7}{@{}l}{\emph{Entire party / organization}}\\
\citet{xie2024improving} & Yes & Entire party & Other relation & Not reported & Not reported & Not addressed\\
\multicolumn{7}{@{}l}{\emph{Multiple units / guarantees}}\\
\citet{xu2021achieving} & No & Full user / party fragment & Replacement & Not reported & Reported & Not addressed\\
\citet{tran2026vertical} & Yes & Embedding / party feature set / sample & Mixed / multiple relations & For comparison & Reported & Not addressed\\
\multicolumn{7}{@{}l}{\emph{Extent not stated}}\\
\citet{wang2024feverless} & No & Sample & Not specified & Not reported & Not reported & Not specified\\
\citet{wu2020privacy} & No & Sample & Add/remove & Not reported & Not reported & Not addressed\\
\citet{mi2023flexible} & Yes & Data instance & Not specified & Not reported & Not reported & Not addressed\\
\citet{ranbaduge2022differentially} & Yes & User's data & Add/remove & Not reported & Not reported & Not addressed\\
\citet{zhao2022vertically} & No & Record & Add/remove & Not reported & Not reported & Not addressed\\
\citet{tran2024differentially} & Yes & Not stated formally & Not specified & Not reported & Not reported & Not addressed\\
\citet{gai2025adaptive} & Yes & Sample & Not specified & Not reported & Not reported & Not addressed\\
\citet{madabushi2025opusvfl} & Yes & Data point / client (informal) & Not specified & Not specified & Not specified & Not addressed\\
\citet{jin2026secure} & Yes & Example contribution & Other relation & Not reported & Not specified & Not addressed\\
\citet{wang2026privacyenhanced} & No & Hospital example (inferred) & Not specified & Not reported & Not reported & Partial overlap discussed\\
\citet{cao2026multicenter} & Yes & Sample / client (informal) & Not specified & Not reported & Not specified & Partial overlap discussed\\
\multicolumn{7}{@{}l}{\emph{VFL granularity not specified}}\\
\citet{le2021fedxgboost} & No & No VFL unit specified & Other relation & Not reported & Not reported & Not specified\\
\citet{liang2021selfsupervised} & Yes & No VFL unit specified & Not specified & Not reported & Not reported & Non-overlapping entities modeled\\
\citet{chen2020vafl} & Yes & No VFL unit specified & Not specified & Not reported & Not reported & Not addressed\\
\citet{mao2024secure} & Yes & No VFL unit specified & Not specified & Not reported & Not reported & Not specified\\
\citet{liao2025privacy} & Yes & No VFL unit specified & Not specified & Not reported & Not reported & Non-overlapping entities modeled\\
\citet{manna2026enhancing} & No & No VFL unit specified & Not specified & Not specified & Not specified & Not addressed\\\hline
\end{tabular}
\end{table*}

Without public pretraining, the private phase runs for $T=50$ epochs. Since
$\sigma \propto \sqrt{T}$, the calibration gap becomes visible at substantially higher
privacy budgets than in Section~\ref{sec:cost-multifragment}. The left panel shows the same ordering as in the main text:
at a fixed budget, Route A injects twice as much noise as Route B, resulting in lower
accuracy. The right panel provides the matched-noise control referenced in Section~\ref{sec:cost-multifragment}: both routes follow the same curve against $\sigma/t$, confirming that the utility gap comes from noise calibration rather than the learning problem.

\paragraph{Protected-granularity sweep without public pretraining.}

Table~\ref{tab:app-scaling-k} repeats the experiment of Table~\ref{tab:exp-scaling-k} with randomly initialized encoders. The ordering remains unchanged: the noise ratio follows $\sqrt{k}$, and the utility gap grows with $k$, reaching $17.1$ and $30.9$ points at $k=4$ for $\varepsilon_{\mathrm{usr}}=30$ and $100$, respectively.

\paragraph{Partial observation without public pretraining.}

Table~\ref{tab:app-missfrag} presents the counterpart of
Table~\ref{tab:exp-missing-fragments} without a public checkpoint. Calibrating on $\Delta_k$ rather than $\Delta_M$ improves accuracy by $9.4$--$12.4$ points at $\varepsilon_{\mathrm{usr}}=10$ and $2.9$--$6.4$ points at $\varepsilon_{\mathrm{usr}}=30$, consistent with the main-text results.
Unlike the comparison in Section~\ref{sec:cost-multifragment}, this experiment
isolates the effect of calibrating to the number of observed fragments rather than
the cost of group privacy.

\subsection{Scaling and validation across datasets}
\label{app:scaling}

\subsubsection{Number of parties}
\label{app:parties}

Table~\ref{tab:exp-hapt-scaling} measures the overhead of
Route A in budget rather than in noise; it grows with the number of parties, reaching $6.4$ to
$7.9$ at $M=10$.

\begingroup\color{black}
\begin{table}[H]
\centering\footnotesize
\caption{Privacy-budget overhead of lifted calibration as the number of parties grows.}
\label{tab:exp-hapt-scaling}
\begin{tabular}{@{}lccccc@{}}
\hline
$M$           & 2 & 4 & 6 & 8 & 10\\
\hline
@60\% & 1.50 & 2.97 & 5.50 & 5.75 & 7.85\\
@70\% & 1.38 & 2.96 & 5.27 & 6.00 & 6.87\\
@80\% & 1.26 & 2.96 & 4.51 & 5.72 & 6.36\\
\hline
\end{tabular}
\end{table}
\endgroup

\subsubsection{Validation on CIFAR-10}
\label{app:cifarval}

Table~\ref{tab:exp-hapt-calibration-release} reproduces the release-structure effect with four ResNet-18 encoders trained from scratch under release noise. At $\varepsilon_{\mathrm{usr}}=1000$, \textsc{conc} B and both \textsc{mean} arms agree within $0.2$ points, while \textsc{conc} A trails by $7.2$ points. At $\varepsilon_{\mathrm{usr}}\le100$, differences remain below the $3.2$-point seed spread.

\FloatBarrier
\app{Structured audit of DP-VFL privacy guarantees}{app:audit}
\usedin{sec:audit}{Related Work}
\small

\rmk{We audited the DP-VFL works cited above to identify what they protect and under
which adjacency relation (Table~\ref{tab:audit}). Among the 35 audited works, 11
name a unit without specifying its extent across parties, six do not tie their
DP analysis to a specific VFL data unit, and 12 leave the type of change unspecified.
Three report a comparison between fragment- and user-level guarantees. Group
privacy appears in two works: one uses it for comparison, and the other lifts
coordinate protection to a local row.}

\paragraph{Differential privacy in VFL: what is privatized?}
Some DP-VFL works protect intermediate representations,
such as embeddings and activations, or input data
\citep{wang2020hybrid,liang2021selfsupervised,chen2020vafl,liao2025privacy,tran2026vertical,mi2023flexible,madabushi2025opusvfl,cao2026multicenter}.
Others target gradients or model parameter updates
\citep{le2021fedxgboost,wu2024practical,wang2023unified,zhang2025dpzv,jin2026secure,wang2026privacyenhanced,manna2026enhancing}.

These mechanisms act on different communication flows:
intermediate representations are forward messages observed by
the server, whereas gradients are typically sent back to the
parties during training.

Other works illustrate the same heterogeneity. Some privatize
objective function terms, model parameters, or the final model
release \citep{xu2021achieving,ranbaduge2022differentially}.
Tree-based and boosting methods instead target protocol statistics
or tree reconstruction messages
\citep{wang2024feverless,zhu2023pivodl,tian2024federboost,wu2020privacy}.
Others protect protocol-specific messages, including clustering
summaries and primitive-level outputs
\citep{li2022opboost,cohenaddad2023primitives,li2023differentially},
or raw and transformed feature values
\citep{zhang2025dptbvfl,tang2025data}.

Labels form a separate category. Some works propose direct privacy
protection, while others study label leakage through protocol
messages
\citep{yang2022differentially,takahashi2023eliminating,zhu2023pivodl,wang2024feverless}.

\section*{Ethical Considerations}

Our reconstruction attack serves as a proof of concept under strong adversarial assumptions to demonstrate the privacy risks associated with cross-party correlations in VFL, rather than to target real-world systems. All experiments are conducted in controlled settings using publicly available benchmark datasets. While the attack could be misused, our goal is to better understand these risks and develop differential privacy guarantees that account for cross-party correlations in VFL.

\FloatBarrier
\end{document}

%% file: tables/tab_existing.tex
\providecommand{\fillme}{\textcolor{black!25}{\rule[-0.2ex]{1.6em}{1.6ex}}}
\begin{table*}[t]
\centering\footnotesize
\setlength{\tabcolsep}{2.6pt}
\caption{\mdseries\textbf{The same mechanisms at matched release-only calibration targets $\varepsilon_{\mathrm{usr}}$ on CIFAR-10} ($M=4$, $T=20$, zCDP conversion). At $\varepsilon_{\mathrm{usr}}=5.3$, $\sigma_B$ equals $\sigma_A$ at $11.6$. Route B gains up to $37.9$ points over Route A.}
\label{tab:baselines-cifar}
\begin{tabular}{@{}l@{\hskip 5pt}c@{\hskip 6pt}rrrrrrr@{\hskip 10pt}rrrrrrr@{}}
\hline
& & \multicolumn{7}{c}{pretrained, fine-tuned} & \multicolumn{7}{c}{from scratch}\\
\cmidrule(lr){3-9}\cmidrule(lr){10-16}
& & & \multicolumn{2}{c}{$\varepsilon_{\mathrm{usr}}=5.3$} & \multicolumn{2}{c}{$\varepsilon_{\mathrm{usr}}=11.6$} & \multicolumn{2}{c}{$\varepsilon_{\mathrm{usr}}=106.5$} & & \multicolumn{2}{c}{$\varepsilon_{\mathrm{usr}}=5.3$} & \multicolumn{2}{c}{$\varepsilon_{\mathrm{usr}}=11.6$} & \multicolumn{2}{c}{$\varepsilon_{\mathrm{usr}}=106.5$}\\
\cmidrule(lr){4-5}\cmidrule(lr){6-7}\cmidrule(lr){8-9}\cmidrule(lr){11-12}\cmidrule(lr){13-14}\cmidrule(lr){15-16}
method & $\sigma_A/\sigma_B$ & clear & B & B$-$A & B & B$-$A & B & B$-$A & clear & B & B$-$A & B & B$-$A & B & B$-$A\\
\hline
\multicolumn{16}{@{}l}{\emph{DP mechanisms on embeddings}}\\
VFL-AFE~\citep{mi2023flexible} & 2.00 & 87.2 & 47.6 & +30.3 & 72.3 & +26.0 & 82.9 & +2.6 & 78.7 & 42.7 & +27.1 & 61.8 & +20.5 & 76.3 & +2.1\\
PBM-VFL~\citep{tran2026vertical}, Gaussian LDP baseline & 2.00 & 87.5 & 26.3 & +14.5 & 59.0 & +30.7 & 78.8 & +2.3 & 78.9 & 30.2 & +17.5 & 49.9 & +19.8 & 58.6 & $-$0.7\\
OPUS-VFL~\citep{madabushi2025opusvfl} & 2.20 & 86.9 & 10.8 & +0.7 & 22.4 & +9.8 & 69.1 & +12.4 & 77.7 & 10.0 & 0.0 & 16.4 & +6.4 & 43.0 & +8.3\\
VAFL~\citep{chen2020vafl} & 2.00 & 85.9 & 41.0 & +20.2 & 67.4 & +26.4 & 78.1 & +2.4 & 73.9 & 37.2 & +15.9 & 47.1 & +10.6 & 55.8 & +1.7\\
MFVFL-DP~\citep{liao2025privacy} & 2.00 & 87.3 & 61.8 & +32.8 & 78.0 & +18.0 & 82.6 & +0.9 & 79.0 & 60.0 & +16.4 & 69.6 & +8.9 & 70.2 & $-$2.2\\
VFLAIR~\citep{zou2024vflair}, $3{+}1$ & 1.73 & 87.4 & 72.6$^{\ddagger}$ & 0.0 & 73.0$^{\ddagger}$ & +0.4 & 80.3 & +3.6 & 78.2 & 58.2 & +0.5 & 60.2 & +1.6 & 69.3 & +3.9\\
VIM~\citep{xie2024improving} & 2.00 & 86.7 & 56.3 & +6.3 & 62.1 & +6.1 & 74.0 & +4.5 & 81.6 & 32.1 & +3.4 & 35.5 & +2.7 & 46.3 & +6.1\\
\hline
\multicolumn{16}{@{}l}{\emph{Split VFL without DP, our release}}\\
PlugVFL~\citep{sun2024plugvfl} & 2.00 & 87.5 & 72.4 & +37.9 & 80.1 & +7.2 & 82.8 & +0.6 & 78.7 & 62.1 & +20.1 & 71.0 & +8.8 & 69.8 & $-$3.0\\
LASER-VFL~\citep{valdeira2025vertical} & 2.00 & 87.9 & 29.6 & +14.1 & 66.4 & +37.1 & 79.3 & +0.4 & 77.9 & 28.8 & +14.1 & 50.1 & +20.1 & 52.2 & $-$1.1\\
\hline
\end{tabular}
\par\smallskip\raggedright\scriptsize $\varepsilon_{\mathrm{usr}}=5.3$, $11.6$, $106.5$ (zCDP conversion, as in the other tables) is the same $\sigma$ as exact Gaussian $\varepsilon_{\mathrm{usr}}=1$, $10$, $100$.
B: Route B; B$-$A: gain over Route A; Accuracy in \%, mean over $3$ seeds.
$^{\ddagger}$Within $0.5$ of the accuracy when the release carries noise only. Implementation choices for each mechanism and the sign of B$-$A at $\varepsilon_{\mathrm{usr}}=106.5$ are given in Appendix~\ref{app:reimpl}.
\end{table*}

%% file: tables/tab_priorwork_appendix.tex
\begin{table*}[!t]
\centering\footnotesize
\caption{\mdseries\textbf{What published split-VFL mechanisms state and support}, each in its own setting. None states a
user-level guarantee for the training transcript; several need each party's release at the server.}
\label{tab:baselines-stated}
\begin{tabular}{@{}l@{\hskip 5pt}l@{\hskip 7pt}c@{\hskip 8pt}p{5.0cm}@{\hskip 8pt}l@{\hskip 8pt}l@{\hskip 10pt}r@{}}
\hline
& & & & & \multicolumn{2}{c}{$\varepsilon$ of the paper's own noise}\\
\cmidrule(l){6-7}
method & data & $M$ & stated guarantee & server fusion & stated & $\varepsilon_{\mathrm{usr}}$\\
\hline
VFL-AFE~\citep{mi2023flexible} & CIFAR-10 & 2 & $(\varepsilon,\delta)$ per release; data instance & concatenation & $\leq 1$ per release & $\leq 10.2$\\
PBM-VFL~\citep{tran2026vertical}, PBM & Activity & 5 & party level over training; user, one release & secure sum & not given & $\geq 2.9{\cdot}10^{3}$\\
\quad Gaussian LDP baseline & Activity & 5 & matched to one PBM release & sum & as PBM & $1.2{\cdot}10^{3}$--$6.9{\cdot}10^{3}$\\
OPUS-VFL~\citep{madabushi2025opusvfl} & MNIST & 5 & $(\varepsilon,\delta)$ per round, no theorem; unit undefined & concatenation & $0.5$--$1$ per round & $\infty^{\dagger}$\\
VAFL~\citep{chen2020vafl} & MNIST & 7 & $\mu$-GDP up to $O(\cdot)$; unit not stated & linear, unspecified & not given & $\infty^{\dagger}$\\
MFVFL-DP~\citep{liao2025privacy} & 6 sets & 3--6 & Gaussian rule, $\Delta_2$ unbounded; unit not stated & tensor denoising, mean & not given & $\infty^{\dagger}$\\
VFLAIR~\citep{zou2024vflair} & MNIST & 1 & none & sum of predictions & none & $\geq 7{\cdot}10^{3}$\\
VIM~\citep{xie2024improving} & 4 sets & 4--14 & party level over training (RDP) & per-party heads & 8 per party & 3.7--10.8\\
\hline
\end{tabular}
\par\smallskip\raggedright\scriptsize $\varepsilon_{\mathrm{usr}}$: exact user-level $\varepsilon$ ($\delta=10^{-5}$) of the embeddings released with the paper's own noise, over its own settings. The encoders are trained on private data, so it is a lower bound on the $\varepsilon$ of the training transcript. $\geq$: lower bound on the exact value. VFL-AFE: the bound is reached at $\varepsilon=1$, the largest value its rule covers. VFLAIR: for every noise level. VIM: four datasets, noise multiplier at least $5$. Secure aggregation requires a sum.
$^{\dagger}$Not established: we found no finite bound on the release enforced by the paper's training, so no finite $\varepsilon_{\mathrm{usr}}$ follows from its stated setting. This does not claim that the sensitivity is unbounded.
\end{table*}